%% file: main.tex
\documentclass[reprint,aps,prl,twocolumn,superscriptaddress,nofootinbib,floatfix]{revtex4-2}
\usepackage{graphicx}
\usepackage{amsmath,amssymb}
\usepackage{microtype}
\usepackage{hyperref}
\usepackage{orcidlink}

\hypersetup{
    colorlinks=true,
    linkcolor=blue,
    citecolor=blue,
    urlcolor=blue
}

\newcommand{\optref}[2]{\ifcsname r@#1\endcsname\ref{#1}\else #2\fi}

\begin{document}

\title{Thousandfold Faster Searches via Screened Multiplicative Matched Filtering}

\author{Keisi Kacanja\orcidlink{0009-0004-9167-7769}}
\affiliation{Department of Physics, Syracuse University, Syracuse, New York 13244, USA}

\author{Alexander H. Nitz\orcidlink{0000-0002-1850-4587}}
\email{ahnitz@syr.edu}
\affiliation{Department of Physics, Syracuse University, Syracuse, New York 13244, USA}

\date{\today}

\begin{abstract}
Matched filtering is the standard method for detecting weak phase-coherent signals in noisy data in gravitational-wave astronomy. Standard Fourier-domain implementations correlate multi-hundred-second data segments that far exceed processor cache capacities, leading to algorithms that are bottlenecked by memory bandwidth. We introduce a hierarchical matched-filtering method that factors each waveform of a template bank into three filter components. The first two components factor out the common phase evolution of large nested groups of templates, while the third component contains the remaining unique portion of each template. Because the first two components are shared between many templates, the computational cost is dominated by applying this final filter. Each final filter is small enough ($< 0.25\,\mathrm{s}$) to stay in processor cache. These short filters allow us to process the data in $1\,\mathrm{s}$ blocks. Because nearly all blocks contain no signal and the global search threshold corresponds to a rare excursion in any individual block, a quick screening check rules out $> 98\%$ of blocks without evaluating the full-resolution filter. Our approach accelerates matched filtering by $770$--$2{,}200\times$ while matching or exceeding standard search sensitivity. This reduces a one-year, two-detector binary neutron star search to hours on a desktop workstation and makes $10^7$--$10^9$-template searches for subsolar-mass, eccentric, spin-precessing, and next-generation observatory signals practical on existing clusters. The method also applies to similarly structured problems that demand high sensitivity and use large-bank searches with a shift-invariant coordinate and smooth relative phase evolution across nearby templates.
\end{abstract}

\maketitle

\paragraph{Introduction.}\label{sec:intro}
Gravitational-wave observations have grown from the first binary black hole detection~\cite{LIGOScientific:2016aoc} to hundreds of compact-binary mergers in Advanced LIGO, Virgo, and KAGRA data across collaboration and community catalogs~\cite{LIGOScientific:2014pky,VIRGO:2014yos,KAGRA:2021vkt,Nitz:2021zwj,Olsen:2022pin,LIGOScientific:2025hdt}. These detections probe compact-object populations~\cite{Mapelli:2020vfa,Roulet:2021hcu} and strong-field gravity~\cite{Isi:2019aib,Capano:2021etf}. Additionally, the binary neutron star (BNS) merger GW170817 linked compact-binary mergers to short gamma-ray bursts, heavy-element nucleosynthesis, and constraints on the nuclear equation of state~\cite{LIGOScientific:2017vwq,LIGOScientific:2017ync,Kasen:2017sxr,De:2018uhw,LIGOScientific:2018cki,Capano:2019eae}. Because inspiral signals enter the band below the instantaneous detector noise, detecting them relies on matched-filter searches that coherently integrate signal phase across the band, from single orbital cycles for heavy black holes to thousands for neutron-star and subsolar-mass binaries~\cite{Allen:2005fk,Usman:2015kfa,Cannon:2011vi,Messick:2016aqy,Adams:2015ulm,Chu:2020pjv,Nitz:2018rgo}.

Maintaining phase coherence across wide parameter spaces makes large-bank matched filtering computationally expensive. Tracking signal phase to a fraction of a radian requires correlating continuous strain against $10^5$--$10^6$ aligned-spin templates in standard searches~\cite{Usman:2015kfa,Davies:2020tsx,DalCanton:2020vpm}, and $10^6$--$10^8$ templates when searching broader mass, spin, eccentricity, or low-frequency regimes~\cite{Harry:2016ijz,Soni:2024cdb,Dhurkunde:2023qoe,McIsaac:2023ijd,Kacanja:2026byy,Akyuz:2026zet,Punturo:2010zza,Evans:2021gyd}. Standard pipelines based on \texttt{FINDCHIRP}~\cite{Allen:2005fk} evaluate matched filters in the frequency domain via the Fast Fourier Transform (FFT), reducing the cost of correlating $N$ samples per template from $\mathcal{O}(N^2)$ to $\mathcal{O}(N\log N)$. Even so, long-duration signals use $256$--$1024\,\mathrm{s}$ segments whose inverse FFTs exceed processor caches and remain bound by memory bandwidth. Exploring wider parameter spaces or independently verifying catalogs from public strain data~\cite{LIGOScientific:2019lzm,KAGRA:2023pio,Nitz:2018imz,Nitz:2020oeq,Nitz:2021uxj,Nitz:2021zwj,Olsen:2022pin} has been restricted to groups with large computing clusters.

\begin{figure*}[t]
  \centering
  \includegraphics[width=\textwidth]{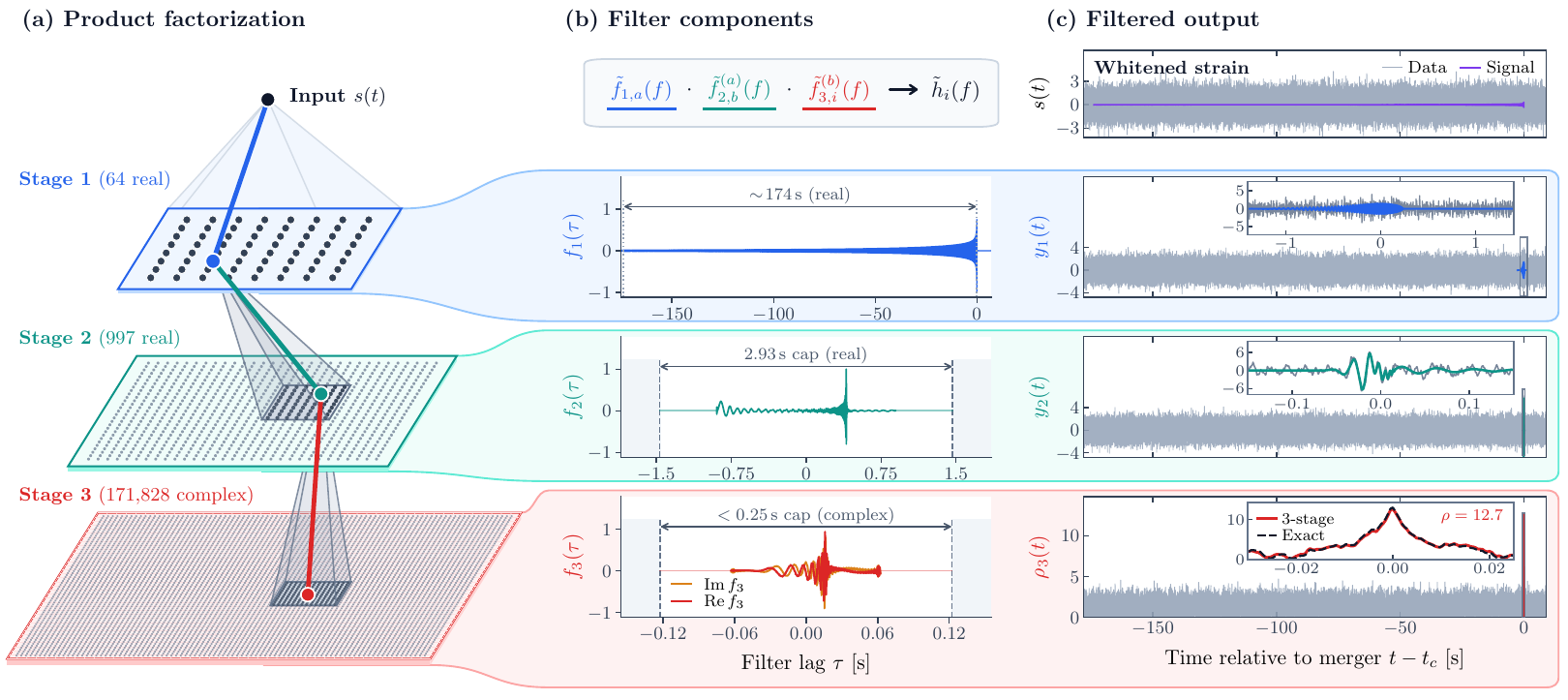}
  \vspace{-1.0em}
  \caption{Factoring long inspiral waveforms across three stages compresses multi-minute BNS templates into sub-second filters ($171{,}828$-template bank, $20$--$800\,\mathrm{Hz}$).
  (a)~Each template factors as $\tilde{h}_i(f) \approx \tilde{f}_{1,a}(f)\,\tilde{f}_{2,b}^{(a)}(f)\,\tilde{f}_{3,i}^{(b)}(f)$ with shared factors that total $64$ Stage-1 reference templates and $997$ Stage-2 filters along with $171{,}828$ individual complex-valued Stage-3 filters that recover both signal phases.
  (b)~Filter durations shrink from $\sim 174\,\mathrm{s}$ for an example Stage-1 template (up to $275\,\mathrm{s}$ across the bank) to $\le 2.93\,\mathrm{s}$ (Stage~2) and $< 0.25\,\mathrm{s}$ (Stage~3).
  (c)~A simulated $\rho = 12.7$ BNS signal in noise is progressively compressed across Stages~1--3 into the complete matched-filter SNR time series. Shared parent filters amortize earlier stages across the bank.}
  \label{fig:dechirp}
\end{figure*}

Alternative search strategies generally remain within an order of magnitude of direct FFT filtering or trade sensitivity for speed. Singular value decomposition (SVD)~\cite{Cannon:2011vi,Messick:2016aqy,Ewing:2023qqe,Huang:2024mwa,Huang:2025pkd}, multi-band FFTs~\cite{Adams:2015ulm,Aubin:2020goo,Allene:2025saz}, and parallel infinite-impulse-response (IIR) filters~\cite{Hooper:2011rb,Chu:2020pjv} restructure the correlation, but still evaluate every template output and trade initial filtering for reconstruction costs. Hierarchical searches~\cite{Gadre:2018wsb,Soni:2021vls,Dhurkunde:2021csz} require low single-detector thresholds that have typically forced frequent follow-ups. Two-stage dechirping~\cite{Nitz:2026fyr} compresses templates into shorter filters, but was only able to achieve $\sim 8$--$10\times$ speedup. Unmodeled wavelet searches~\cite{Klimenko:2015ypf,Drago:2020kic} lose sensitivity to long inspirals by diluting power across time-frequency pixels, while machine-learning searches~\cite{Marx:2024wjt,Marx:2025jol,Gupta:2026paz} typically truncate inputs to seconds-long windows, reducing their sensitivity, and require full reanalysis to calculate their false-positive rate.

In this Letter, we show that factoring templates multiplicatively across three stages compresses long waveforms into sub-second final-stage filters. Correlations then decouple into $1\,\mathrm{s}$ data blocks that fit in processor cache. Within each block, inexpensive low-frequency checks shared across nearby templates screen out quiet data before full-rate filtering or signal-consistency tests run. Requiring a loud trigger in only one detector, with targeted follow-up of that template in the partner detector, allows a higher screening threshold so early checks discard nearly all noise blocks and the speedups compound across stages. We benchmark a reference $171{,}828$-template aligned-spin BNS search ($20$--$800\,\mathrm{Hz}$) over one week of Advanced LIGO O2 data (H1 and L1, $5.36\,\mathrm{d}$ coincident livetime) around GW170817~\cite{LIGOScientific:2017vwq,LIGOScientific:2019lzm}, integrated with standard PyCBC ranking~\cite{Nitz:2017svb,Usman:2015kfa,Davies:2020tsx}. Across conservative and fast presets (Table~\ref{tab:presets}), this achieves $768\times$ and $2{,}173\times$ desktop speedups while matching or exceeding standard PyCBC sensitivity.

\begin{table}[b]
\vspace{-0.5em}
\scriptsize
\caption{Operating presets for the reference O2 BNS search. The \emph{conservative} preset targets $\lesssim 0.1\%$ single-template SNR loss; the \emph{fast} preset relaxes factorization, screening, and background estimation time slides for a $3\times$ speedup with only negligible loss in search sensitivity.}
\label{tab:presets}
\begin{ruledtabular}
\begin{tabular}{lcc}
Configuration / Metric & Conservative & Fast \\
\colrule
Stage-1 / Stage-2 min.\ overlap & $0.9999 / 0.999$ & $0.999 / 0.99$ \\
Stage-1 / Stage-2 filter count & $64 / 997$ & $37 / 466$ \\
Median bank match $\mathcal{M}$ & $0.9994$ & $0.9922$ \\
Screening cutoffs $f_k$ $[\mathrm{Hz}]$ & $256, 512, 1024$ & $128, 256, 512$ \\
Primary $\rho_\mathrm{th}$ (false dismissal $\alpha$) & $6.0$ ($10^{-3}$) & $6.5$ ($10^{-2}$) \\
Partner follow-up span (bins) & $\pm 12.5\,\mathrm{s}$ ($1{,}000$) & $\pm 1.25\,\mathrm{s}$ ($100$) \\
\colrule
Desktop speedup vs.\ Std. PyCBC & $768\times$ & $2{,}173\times$ \\
BNS range at $\mathrm{IFAR}=1\,\mathrm{yr}$ $[\mathrm{Mpc}]$ & $99.9 \pm 1.9$ & $99.6 \pm 1.9$ \\
\end{tabular}
\end{ruledtabular}
\end{table}

\paragraph{Hierarchical Template Factorization.}\label{sec:factorization}
For strain $s(t)$ with one-sided noise power spectral density (PSD) $S_n(f)$ and unit-norm template $\tilde{h}_i(f)$, the complex matched-filter signal-to-noise ratio (SNR) time series is
\begin{equation}
  \rho_i(t) = 4 \int_{f_\mathrm{low}}^{f_\mathrm{high}} \frac{\tilde{s}(f)\,\tilde{h}_i^*(f)}{S_n(f)}\, e^{2\pi i f t}\,\mathrm{d}f .
  \label{eq:snr}
\end{equation}
Evaluating Eq.~\eqref{eq:snr} directly requires million-point inverse FFTs per template. Nearby templates in parameter space, however, share nearly the same phase evolution and differ only by a slowly varying residual phase $\delta\Psi(f)$ across the sensitive band~\cite{Nitz:2026fyr}. Rather than projecting onto a linear basis, we factor each waveform across three multiplicative stages [Fig.~\ref{fig:dechirp}(a)],
\begin{equation}
  \tilde{h}_i(f) \approx \tilde{f}_{1,a(i)}(f)\,\tilde{f}_{2,b(i)}^{(a)}(f)\,\tilde{f}_{3,i}^{(b)}(f) .
  \label{eq:three_stage}
\end{equation} 
Because multiplication in frequency corresponds to shift-invariant convolution in time, removing common phase evolution at $N_1 \ll N_T$ coarse Stage-1 references compresses the remaining component factors into short finite-impulse-response (FIR) filters at Stages~2--3 [Fig.~\ref{fig:dechirp}(b)]. Linear-basis methods such as SVD must still reconstruct each template time series across $L$ basis modes at $\mathcal{O}(L)$ operations per sample (exceeding the $\mathcal{O}(\log N)$ cost of direct FFTs once $L \gtrsim \log_2 N$). Factorization exploits template-space redundancy without giving up fast Fourier-domain convolution.

\begin{figure*}[t]
  \centering
  \includegraphics[width=\textwidth]{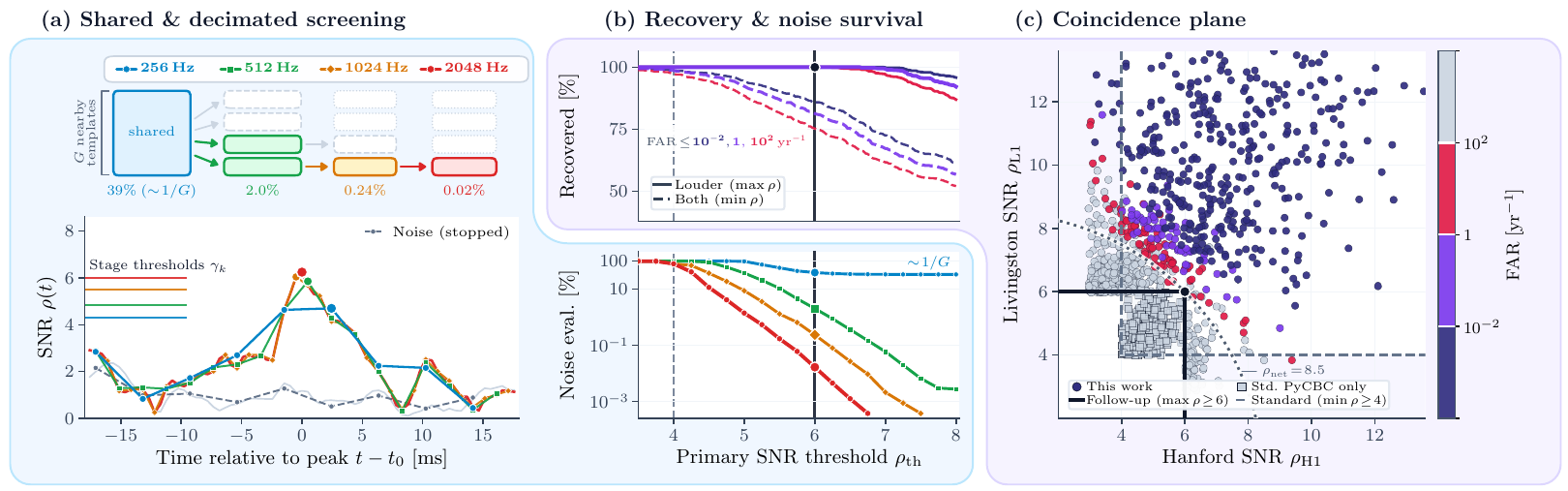}
  \vspace{-1.0em}
  \caption{Reduced-resolution screening stages are used to filter out blocks that will not contain an SNR peak above threshold. This procedure rejects $> 99.98\%$ of full-resolution matched-filter evaluations.
  (a)~The sequence of reduced-resolution SNR time series used to screen data blocks along with the threshold $\gamma_k$ applied to each stage (bottom). Refinement stops the moment a threshold is not met. The $256\,\mathrm{Hz}$ check is shared for $G = 2$--$4$ nearby templates ($\sim 1/G$ checks per template). A schematic picture of the process along with the number of effective evaluations at each stage is shown (top).
  (b)~The fraction of recovered signals for different false-alarm rates (top) and fraction of noise-containing data blocks that need to be evaluated at a given resolution (bottom) are shown as a function of the SNR threshold.
  (c)~Recovered O2 BNS injections in $(\rho_\mathrm{H1}, \rho_\mathrm{L1})$: all $\mathrm{FAR} \le 1\,\mathrm{yr}^{-1}$ detections satisfy $\max\rho > 6.6$. Standard PyCBC coincidences with $\max\rho < 6$ (squares) have $\mathrm{FAR} \ge 433\,\mathrm{yr}^{-1}$, while the new follow-up procedure recovers companions below $\min\rho = 4$.}
  \label{fig:screening_coinc}
\end{figure*}

For our reference O2 search, a $171{,}828$-template BNS bank is created using stochastic placement~\cite{Kacanja:2024pjh} at a minimal match of $0.97$ and covers chirp mass $\mathcal{M}_c \in [0.87, 2.18]\,M_\odot$, mass ratio $q \in [1, 2]$, and $|\chi_{1z,2z}| \le 0.4$. The factorized templates are precomputed once via an inexpensive greedy algorithm that guarantees the capped filter duration of each stage. In our conservative preset (Table~\ref{tab:presets}), the bank factors into $64$ coarse Stage-1 reference waveforms, $997$ intermediate Stage-2 FIR filters ($\le 2.93\,\mathrm{s}$), and $171{,}828$ short Stage-3 filters ($< 0.25\,\mathrm{s}$). During a search, each $512\,\mathrm{s}$ strain segment is weighted once by its local inverse PSD, $\tilde{s}(f)/S_n(f)$, correlated against the $64$ real Stage-1 references, and refined through the $997$ real Stage-2 filters. Complex Stage-3 filters are then applied on overlapping $1.0\,\mathrm{s}$ ($N = 2048$) blocks to recover both signal phases [Fig.~\ref{fig:dechirp}(c)]. Because weighting by $1/S_n(f)$ commutes through Eq.~\eqref{eq:three_stage}, slow PSD drifts and narrow spectral lines require no bank regeneration; only per-template normalizations are updated from the local PSD. At Stage~3, our matched filter fuses frequency multiplication, inverse FFTs, and peak extraction, which avoids intermediate memory traffic~\cite{Nitz:2026yol}. This speedup in the final stage is partly what necessitates a three-stage factorization to keep the earlier stages subdominant.

\paragraph{Screening and Network Follow-Up.}\label{sec:screening}
After factorization, matched filtering is dominated by short Stage-3 filters. Low-frequency screening accelerates this stage further by discarding blocks that do not contain a significant SNR peak early. 
Signal SNR power ($\sigma^2 \propto \int f^{-7/3} S_n^{-1}(f)\,\mathrm{d}f$) lies mostly at low frequencies ($93\%$ below $256\,\mathrm{Hz}$ and $99\%$ below $512\,\mathrm{Hz}$ for BNS). Standard searches evaluate the full $2048\,\mathrm{Hz}$ sample rate everywhere so discrete time samples resolve the narrow SNR peak. Because each Stage-3 filter is now $< 0.25\,\mathrm{s}$, each data block on its own is less likely to contain an SNR peak above any given threshold. This reduction in trials factor for the test is what makes pre-screening highly effective. In each $1.0\,\mathrm{s}$ block, we evaluate coarse inverse FFTs truncated at $256$, $512$, and $1024\,\mathrm{Hz}$ before full $2048\,\mathrm{Hz}$ peak refinement [Fig.~\ref{fig:screening_coinc}(a); fast cutoffs in Table~\ref{tab:presets}]. Each screening stage uses a threshold $\gamma_k$ calibrated from the cumulative template power up to that frequency along with the loss from a peak lying between samples to bound the false-dismissal probability $\alpha$ for a marginal signal at $\rho = \rho_\mathrm{th}$~\cite{Nitz:2026yol}. Because neighboring Stage-3 filters share nearly identical phase evolution at the lowest frequencies, the initial screening stage is shared across groups of $G = 2$--$4$ nearby templates; this enables rejection of entire template groups without needing full evaluation.

\begin{figure*}[t]
  \centering
  \includegraphics[width=\textwidth]{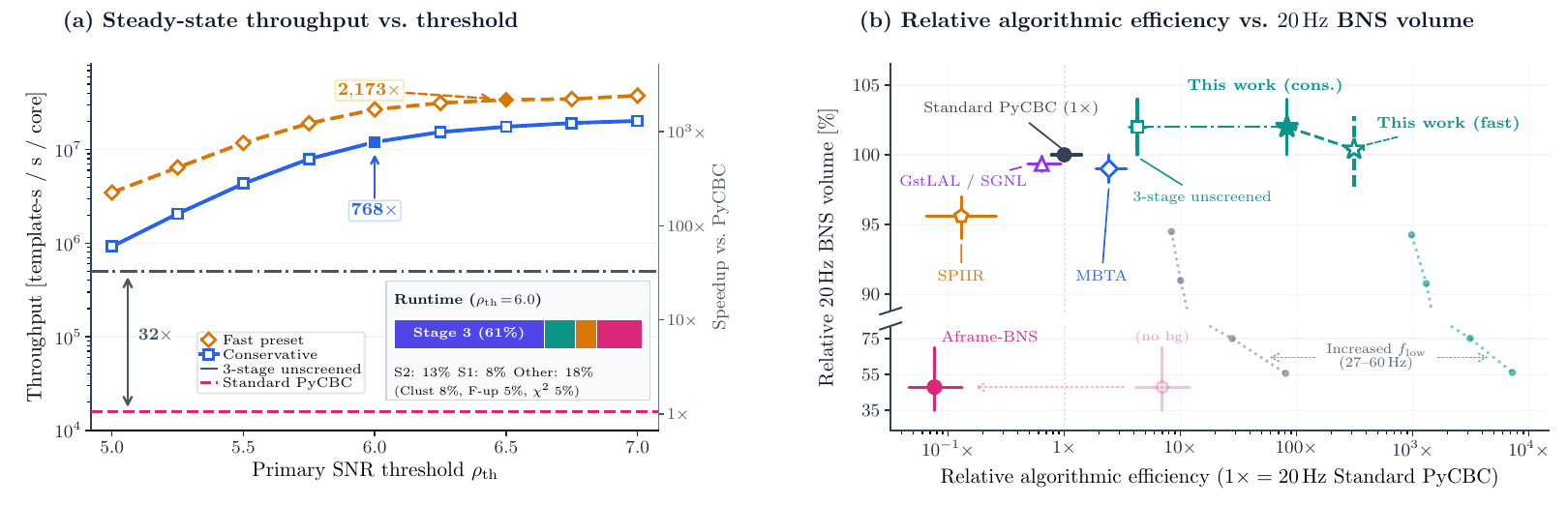}
  \vspace{-1.0em}
  \caption{Our method accelerates searches by three orders of magnitude on a desktop CPU by both cutting floating-point operations and achieving better hardware utilization.
  (a)~Per-core speedup vs.\ standard PyCBC using O2 data ($171{,}828$ templates) as a function of the primary SNR threshold $\rho_\mathrm{th}$. A comparison to the standard PyCBC method is shown (pink dashed) along with three-stage factorization alone (gray dash-dotted). An inset shows a breakdown of the steady-state computational cost. Two preset configurations are highlighted (filled markers, presets in Table~\ref{tab:presets}).
  (b)~Algorithmic efficiency (inverse floating-point cost, $1\times$ = standard PyCBC; Supplemental Material) versus relative $20\,\mathrm{Hz}$ BNS sensitive volume compared against various GW searches including \texttt{MBTA}~\cite{Adams:2015ulm,Aubin:2020goo,Allene:2025saz}, \texttt{GstLAL}/\texttt{SGNL}~\cite{Cannon:2011vi,Huang:2024mwa,Huang:2025pkd}, \texttt{SPIIR}~\cite{Hooper:2011rb,Chu:2020pjv}, and \texttt{Aframe-BNS}~\cite{Gupta:2026paz} (faint pink circle: without background estimation). Our new method achieves $83\times$ (conservative) and $318\times$ (fast) fewer operations at full sensitivity. The remaining performance gain is achieved by better hardware utilization. To illustrate how analyses trade sensitivity for speed, dotted curves show coarser $f_\mathrm{low} = 27$--$60\,\mathrm{Hz}$ banks for standard PyCBC (gray) and our algorithm (teal).}
  \label{fig:speedup_frontier}
\end{figure*}

Screening efficiency depends strongly on the single-detector threshold $\rho_\mathrm{th}$ [Fig.~\ref{fig:screening_coinc}(b)], because higher thresholds make it easier for the screening stages to reject a data segment early. Standard pipelines apply a low symmetric cut near $\rho_\mathrm{th} \approx 4.0$ in every detector to retain unequal-SNR coincident events. However, in a network with two dominant detectors, a false-alarm rate $\mathrm{FAR} \le 1\,\mathrm{yr}^{-1}$ requires network SNR $\rho_\mathrm{net} = \sqrt{\rho_1^2 + \rho_2^2} \gtrsim 8.5$ and thus at least one detector above $\max(\rho_1, \rho_2) \ge 6.0$ [Figs.~\ref{fig:screening_coinc}(b) and \ref{fig:screening_coinc}(c)]. Triggering at $\rho_\mathrm{th} = 6.0$ retains nearly all candidates down to electromagnetic follow-up thresholds of $1\,\mathrm{month}^{-1}$ and $1\,\mathrm{week}^{-1}$ [and lowering $\rho_\mathrm{th}$ to $5.5$ still sustains a $276\times$ speedup, or $752\times$ fast; Fig.~\ref{fig:speedup_frontier}(a)]. Raising $\rho_\mathrm{th}$ from $4.0$ to $6.0$ ($6.5$ fast) via partner follow-up thus provides $\sim 24\times$ ($68\times$ fast) of the total speedup.

Screening each detector independently in our conservative preset ($\rho_\mathrm{th} = 6.0$, $\alpha = 10^{-3}$; Table~\ref{tab:presets}) reduces full-rate $2048\,\mathrm{Hz}$ matched-filter evaluations to $\sim 0.02\%$ ($\sim 0.01\%$ fast) of data blocks. Whenever a trigger passes signal-consistency checks (detailed below) in one detector, we follow up sub-threshold companions~\cite{LIGOScientific:2005gax,Babak:2012zx,Macleod:2015jsa,Zackay:2019btq} by correlating that exact Stage-3 template against the partner detector's cached Stage-2 time series over $\pm 12.5\,\mathrm{s}$ divided into $1{,}000$ bins of $25\,\mathrm{ms}$ ($100$ bins fast). This recovers companions down to $\rho_\mathrm{sec} \approx 2.5$ [End Matter Fig.~\optref{fig:partner_followup}{6}(b)]. The central bin tests astrophysical coincidence, while the surrounding time-shifted bins are used to empirically estimate the background; this can optionally be extended with an exponential tail fit~\cite{CabournDavies:2022par}.

\begin{figure}[t]
  \centering
  \includegraphics[width=\columnwidth]{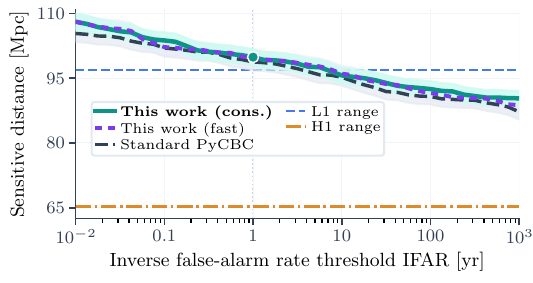}
  \vspace{-1.0em}
  \caption{End-to-end O2 search sensitivity matches or slightly exceeds standard PyCBC from sub-threshold follow-up (inverse false-alarm rate $\mathrm{IFAR} \equiv \mathrm{FAR}^{-1} = 10^{-2}\,\mathrm{yr}$) to high-confidence detections ($10^3\,\mathrm{yr}$). Curves and shaded $1\sigma$ bands show canonical $1.4$--$1.4\,M_\odot$ BNS sensitive distance across the reference O2 search (Table~\ref{tab:presets}, marker at $\mathrm{IFAR} = 1\,\mathrm{yr}$), alongside median single-detector $\rho = 8$ ranges (horizontal lines).}
  \label{fig:o2_validation}
\end{figure}

\paragraph{Signal-Consistency Tests.}\label{sec:consistency}
Non-Gaussian instrument transients (glitches) can produce large SNR peaks. Once filtering is sped up by three orders of magnitude, unoptimized glitch vetoes would dominate runtime. Standard searches suppress glitches with autogating~\cite{Usman:2015kfa} and a $\chi^2$ signal-consistency test~\cite{Allen:2004gu}. This test splits each template into $p$ frequency bands of equal SNR power and verifies that the observed signal accumulates over frequency in proportion to the template rather than from a localized transient. Inconsistent triggers are downweighted via a reweighted statistic~\cite{Usman:2015kfa}.

We retain the entire PyCBC suite of tests~\cite{Allen:2004gu,Usman:2015kfa,Nitz:2017lco,Nitz:2020oeq,Davies:2020tsx} while accelerating when and how signal-consistency tests are evaluated (End Matter). First, we keep only the loudest triggers within each $\pm 1\,\mathrm{s}$ sliding window per Stage-2 template group. This prunes $> 99\%$ of $\chi^2$ evaluations. We also reject inconsistent primary triggers before follow-up to avoid unnecessary second-detector checks. Second, rather than calculating the signal-consistency tests directly from the original input data, we do so from the already condensed output of the Stage-2 filters. Together, signal-consistency tests take only $5\%$ of runtime.

\paragraph{O2 Search Validation.}\label{sec:validation}
We use a 1-week period of O2 containing GW170817 as a reference search. Autogating~\cite{Usman:2015kfa} excises the L1 glitch $1.1\,\mathrm{s}$ before GW170817, which is recovered at $\mathrm{IFAR} \ge 10^4\,\mathrm{yr}$ with SNR matching standard PyCBC to $\lesssim 1\%$. The remaining foreground events agree with the empirical background [End Matter Fig.~\optref{fig:o2_parity}{7}(a)].

To test the sensitivity, simulated BNS signals are injected into the strain. Both presets match or slightly exceed standard PyCBC ($\rho \ge 4.0$) sensitivity, reaching $99\%$--$103\%$ of its canonical $1.4$--$1.4\,M_\odot$ sensitive distance across $\mathrm{IFAR} = 10^{-2}$--$10^3\,\mathrm{yr}$ (Fig.~\ref{fig:o2_validation} and Table~\ref{tab:presets}). Partner follow-up recovers an additional $\sim 3\%$ of $\mathrm{IFAR} \ge 1\,\mathrm{yr}$ detections from unequal-SNR signals missed or downweighted under standard PyCBC's symmetric threshold [End Matter Fig.~\optref{fig:o2_parity}{7}(b)].

\paragraph{Computational Scaling.}\label{sec:frontier}
Figure~\ref{fig:speedup_frontier}(a) shows per-core steady-state speedup (excluding data ingestion and conditioning) relative to standard PyCBC across all $16$ cores of a desktop workstation (AMD Ryzen AI Max+ 395, $120\,\mathrm{W}$ TDP) on O2 data. Three-stage factorization achieves a $32\times$ speedup alone by keeping $1\,\mathrm{s}$ Stage-3 blocks in cache. Enabling frequency screening and partner follow-up reaches $768\times$ in our conservative preset ($\rho_\mathrm{th} = 6.0$) and $2{,}173\times$ in the fast preset ($\rho_\mathrm{th} = 6.5$). This enables filtering one week of two-detector O2 data ($77\%$ duty cycle) in $\sim 14\,\mathrm{min}$ and an observing year in $\sim 12\,\mathrm{h}$ ($\sim 4\,\mathrm{h}$ fast). Stage-3 filtering remains the dominant cost ($61\%$), with Stages~1--2, clustering, follow-up, and $\chi^2$ all subdominant [Fig.~\ref{fig:speedup_frontier}(a) inset].

Our conservative and fast presets require $83\times$ and $318\times$ fewer floating-point operations than standard PyCBC ($\sim 130\times$ and $\sim 500\times$ fewer than time-sliced SVD in \texttt{GstLAL}/\texttt{SGNL}) while retaining full sensitivity. The remaining $\sim 9\times$ wall-clock gain up to $768\times$ comes from higher per-core utilization once memory bandwidth is no longer a bottleneck. A single $120\,\mathrm{W}$ desktop CPU sustains $76\times$--$214\times$ higher real-time throughput per watt than GPU-accelerated \texttt{SGNL} on $400\,\mathrm{W}$ A100 GPUs~\cite{Huang:2024mwa} (Supplemental Fig.~\optref{fig:power_throughput}{S1} and Table~\optref{tab:method_comparison}{SII}).

Screening assumes locally stationary noise; although our benchmarks use real data, periods of poor data quality do reduce speed. Isolated glitches affect only individual blocks, while clustering limits extra $\chi^2$ and follow-up cost ($\lesssim 14\%$ segment overhead). Sustained noise elevations above the $512\,\mathrm{s}$ PSD occur in $< 3\%$ of segments, adding $\sim 3\%$ to full-week runtime. Even on the worst segment (where $\chi^2$ reaches $38\%$ of standard PyCBC runtime), our $\chi^2$ is $> 460\times$ faster and total filtering remains $264\times$ ($502\times$ fast) faster. In cases where the worst performance needs to be bounded, this could be further improved by scaling thresholds by the local PSD variation~\cite{Nitz:2020oeq} or early flagging of highly non-stationary data at Stages~1--2.

This architecture extends directly to low-latency and early-warning searches~\cite{Cannon:2011vi,Nitz:2018rgo,Chu:2020pjv,Adams:2015ulm,DalCanton:2020vpm,Trevor:2026dgs}, where $\sim 1\,\mathrm{s}$ strain frames set the practical latency floor. Stage-3 filters ($< 0.25\,\mathrm{s}$) already process $1.0\,\mathrm{s}$ blocks and Stage-2 filters ($\le 2.93\,\mathrm{s}$) require only short rolling windows, so both retain near-full performance. Only the $64$ longer Stage-1 references incur extra overlap overhead, which preserves nearly the full speedup.

\paragraph{Discussion.}\label{sec:outlook}
Reducing matched-filter search cost by three orders of magnitude while preselecting only significant candidates removes both the filtering and trigger post-processing bottlenecks of large-bank gravitational-wave searches. On clusters previously limited to $\sim 10^6$ templates, coherent banks of $10^7$--$10^9$ templates become practical. This enables comprehensive searches for subsolar-mass binaries with tidal deformability~\cite{Soni:2024cdb,Kacanja:2026byy}, moderately eccentric, spin-precessing, and higher-multipole compact binaries~\cite{Harry:2016ijz,Dhurkunde:2023qoe,McIsaac:2023ijd,Wadekar:2023kym,Wadekar:2023gea,Zhou:2026hcw,Akyuz:2026zet}, and long inspirals in Cosmic Explorer and the Einstein Telescope~\cite{Punturo:2010zza,Evans:2021gyd}. Meanwhile, standard desktop workstations can independently reanalyze full public observing runs~\cite{LIGOScientific:2019lzm,KAGRA:2023pio} directly from raw strain for more typical searches. Almost any group will also have the resources to run custom low-latency analyses in the open-data future of next-generation observatories~\cite{Evans:2021gyd,Evans:2023euw}.

The factorization procedure relies on nearby templates having smooth relative phase and amplitude evolution. This holds for dominant-mode gravitational-wave sources. Mode beating in moderately eccentric binaries with inter-orbit harmonics~\cite{Akyuz:2026zet}, strongly spin-precessing systems~\cite{Harry:2016ijz,Fairhurst:2019vut,McIsaac:2023ijd,Zhou:2026hcw}, or sources with strong higher multipoles~\cite{Mills:2020thr,Wadekar:2023kym,Wadekar:2023gea} introduces frequency-domain oscillations in the composite waveform. However, waveforms decompose into a sum of smooth components~\cite{Fairhurst:2019vut,Wadekar:2023kym,Zhou:2026hcw}. The factorization procedure can be applied to each component individually, and then the screening can be done using the sum of the components. At worst this increases the cost by the required number of components. Filtering a small set of harmonics or modes would remain significantly faster than existing methods. Moreover, when most power lies in one or two dominant harmonics~\cite{Fairhurst:2019vut,McIsaac:2023ijd}, subdominant components need only be evaluated after screening rather than before.

More broadly, template factorization relies only on shift invariance and smooth relative phase evolution across nearby templates (or harmonic modes). Grouped and frequency-based screening compound the gain, especially when signal power sits in a narrow band or fine sampling is needed to resolve sharp correlation peaks. The same approach therefore extends to other large template searches, including binary pulsar acceleration and jerk searches~\cite{Ransom:2002zm,Andersen:2018nsx}, radar detection of maneuvering targets~\cite{Xu:2011}, and frequency-drifting mass spectrometry~\cite{Worner:2022}.

\paragraph*{Data Availability.}
The data that support the findings of this article are openly available~\cite{data_release}, with code in \texttt{PyCBC} (\url{https://github.com/gwastro/pycbc}) and \texttt{matchedfilter}~\cite{Nitz:2026yol}.

\begin{acknowledgments}
\paragraph*{Acknowledgments.}
KK and AHN acknowledge support from Syracuse University for computational resources provided through the OrangeGrid High Throughput Computing (HTC) cluster supported by NSF award ACI-1341006. This research has made use of data or software obtained from the Gravitational Wave Open Science Center (\url{https://gwosc.org}), a service of the LIGO Scientific Collaboration, the Virgo Collaboration, and KAGRA. This material is based upon work supported by NSF's LIGO Laboratory, which is a major facility fully funded by the National Science Foundation, as well as the Science and Technology Facilities Council (STFC) of the United Kingdom, the Max-Planck-Society (MPS), and the State of Niedersachsen/Germany for support of the construction of Advanced LIGO and construction and operation of the GEO600 detector. Additional support for Advanced LIGO was provided by the Australian Research Council. Virgo is funded, through the European Gravitational Observatory (EGO), by the French Centre National de Recherche Scientifique (CNRS), the Italian Istituto Nazionale di Fisica Nucleare (INFN), and the Dutch Nikhef, with contributions by institutions from Belgium, Germany, Greece, Hungary, Ireland, Japan, Monaco, Poland, Portugal, and Spain. KAGRA is supported by Ministry of Education, Culture, Sports, Science and Technology (MEXT), Japan Society for the Promotion of Science (JSPS) in Japan; National Research Foundation (NRF) and Ministry of Science and ICT (MSIT) in Korea; and Academia Sinica (AS) and National Science and Technology Council (NSTC) in Taiwan. Software development was assisted by Claude (Anthropic) and Gemini (Google).
\end{acknowledgments}

\bibliography{references}

\input{endmatter}
\input{supplement}

\end{document}

%% file: endmatter.tex
\renewcommand{\topfraction}{0.95}
\renewcommand{\bottomfraction}{0.95}
\renewcommand{\dbltopfraction}{0.95}
\renewcommand{\textfraction}{0.04}
\renewcommand{\floatpagefraction}{0.85}
\renewcommand{\dblfloatpagefraction}{0.85}
\setcounter{topnumber}{1}
\setcounter{bottomnumber}{3}
\setcounter{totalnumber}{5}
\setcounter{dbltopnumber}{3}

\onecolumngrid
\clearpage
\begin{center}
  \rule{0.92\textwidth}{0.5pt}\\[0.3em]
  \textbf{\normalsize End Matter}
\end{center}
\vspace{-0.5em}
\twocolumngrid
\raggedbottom
\setlength{\textfloatsep}{10pt plus 2pt minus 2pt}
\setlength{\floatsep}{8pt plus 2pt minus 2pt}

\section{Three-Stage Bank Construction}
\label{app:bank_followup}

\begin{figure}[!t]
  \centering
  \includegraphics[width=\columnwidth]{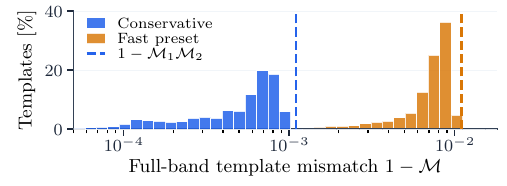}
  \vspace{-1.4em}
  \caption{Histograms show full-band mismatch $1 - \mathcal{M}$ between the original templates and the factorized product across $2{,}048$ templates. The maximum mismatch is consistent with the combined stage bound $1 - \mathcal{M}_1\mathcal{M}_2$ (dashed).}
  \label{fig:bank_followup}
  \vspace{-0.4em}
\end{figure}

We construct the factorized bank in Eq.~\eqref{eq:three_stage} by first sorting templates by leading-order inspiral duration from $f_\mathrm{low}$ so adjacent waveforms differ only by a slowly varying relative phase across frequency~\cite{Nitz:2026fyr} (fast preset values in Table~\ref{tab:presets}). Then we construct the filters bottom-up in two greedy passes. Pass~1 partitions the $171{,}828$ templates around $N_2 = 997$ representative templates chosen from the bank. Each template $\tilde{h}_i(f)$ is assigned to a parent $\tilde{h}_{b(i)}(f)$ by solving for the shortest Stage-3 filter ($< 0.25\,\mathrm{s}$, median $0.10\,\mathrm{s}$) whose product $\tilde{h}_{b(i)}(f)\,\tilde{f}_{3,i}^{(b)}(f)$ matches $\tilde{h}_i(f)$ with overlap $\ge \mathcal{M}_2 = 0.999$. Neighboring groups that can be merged without violating $\mathcal{M}_2$ are pruned. Pass~2 applies the same procedure to those $N_2$ intermediate templates, factoring them into $N_1 = 64$ coarse Stage-1 reference waveforms and Stage-2 filters ($\le 2.93\,\mathrm{s}$) with overlap $\ge \mathcal{M}_1 = 0.9999$. Across the full bank, $99.95\%$ of conservative templates exceed $\mathcal{M}_1\mathcal{M}_2 = 0.9989$ (Fig.~\ref{fig:bank_followup}).

Because data and templates are already bandpassed to $[f_\mathrm{low}, f_\mathrm{high}]$, out-of-band frequencies form a ``don't-care'' region where $\tilde{f}(f)$ can vary smoothly without band-edge ringing. Solving Toeplitz normal equations directly yields a short time-domain filter $f(\tau)$ (regularized against out-of-band spikes) minimizing the in-band residual
\begin{equation}
  \int_{f_\mathrm{low}}^{f_\mathrm{high}} \frac{\bigl|\tilde{h}_\mathrm{target}(f) - \tilde{h}_\mathrm{parent}(f)\,\tilde{f}(f)\bigr|^2}{S_{n,\mathrm{ref}}(f)}\,\mathrm{d}f ,
  \label{eq:fir_lsq}
\end{equation}
weighted by a reference PSD $S_{n,\mathrm{ref}}(f)$ for a slightly better fit (within-run PSD changes negligibly affect mismatch). Alongside the filter taps, we store each template's time shift $\Delta t_i$ and norm ratio $r_i = \sigma_i(S_{n,\mathrm{ref}}) / \sigma_{1,a(i)}(S_{n,\mathrm{ref}})$, with $\sigma^2(S_n) = 4\int_{f_\mathrm{low}}^{f_\mathrm{high}} |\tilde{h}(f)|^2 S_n^{-1}(f)\,\mathrm{d}f$. Because templates in a Stage-1 group have nearly identical amplitude spectra, $r_i$ stays nearly constant as the PSD drifts. We can therefore update per-segment normalizations via $\sigma_i^2(S_n) \approx r_i^2 \sigma_{1,a(i)}^2(S_n)$.

\section{Shared Screening and Network Follow-Up}
\label{app:screening}

On overlapping $1.0\,\mathrm{s}$ ($N = 2048$) Stage-3 blocks, discarding filter wrap-around at the block edges leaves a mean $0.78\,\mathrm{s}$ ($0.82\,\mathrm{s}$ fast) of valid output per block. Each $8\,\mathrm{KB}$ block fits in per-core cache, where we screen it at progressively wider frequency cutoffs $f_k \in \{256, 512, 1024\}\,\mathrm{Hz}$ (Table~\ref{tab:presets}). Because Eq.~\eqref{eq:snr} integrates only over positive frequencies ($\Delta f = 1\,\mathrm{Hz}$), each check evaluates a short $L_k$-point complex inverse FFT ($L_k = f_k \times 1\,\mathrm{s}$). Blocks whose peak SNR falls below $\gamma_k$ are rejected immediately, reserving the full $2048$-sample transform for survivors~\cite{Nitz:2026yol}.

To calibrate $\gamma_k$ for a target full-band threshold $\rho_\mathrm{th}$ and false-dismissal bound $\alpha$, we account for two deterministic losses at cutoff $f_k$. First, truncating the integral at $f_k$ retains a fraction $w_k$ of the template's SNR variance ($w_2 = 1$ at $1024\,\mathrm{Hz}$):
\begin{equation}
  w_k = \frac{\int_{f_\mathrm{low}}^{f_k} |\tilde{f}_{1,a}(f)|^2\, S_n^{-1}(f)\,\mathrm{d}f}{\int_{f_\mathrm{low}}^{f_\mathrm{high}} |\tilde{f}_{1,a}(f)|^2\, S_n^{-1}(f)\,\mathrm{d}f} .
  \label{eq:cum_weight}
\end{equation}
Here $w_k$ is shared across all templates under Stage-1 reference $\tilde{f}_{1,a}(f)$ because Stage-2 and Stage-3 filters have near-unit magnitude. Second, the coarser sample spacing $\Delta t_k = f_k^{-1}$ can fall up to $(2 f_k)^{-1}$ from a continuous-time peak. This reduces the worst-case mean peak amplitude by $\eta_k = \min_{|\delta t| \le (2 f_k)^{-1}} |A_k(\delta t)| \le 1$, where the normalized low-frequency autocorrelation is
\begin{equation}
  A_k(\delta t) = \frac{\int_{f_\mathrm{low}}^{f_k} |\tilde{f}_{1,a}(f)|^2\, S_n^{-1}(f)\, e^{2\pi i f \delta t}\,\mathrm{d}f}{\int_{f_\mathrm{low}}^{f_k} |\tilde{f}_{1,a}(f)|^2\, S_n^{-1}(f)\,\mathrm{d}f} .
  \label{eq:autocorr}
\end{equation}
Because the coarse check shares in-band noise with the full-band SNR while frequencies above $f_k$ add independent variance $1 - w_k$, we simulate correlated Gaussian noise conditioned on a full-band peak $\ge \rho_\mathrm{th}$. This sets the $\gamma_k$ thresholds below $\eta_k \sqrt{w_k}\,\rho_\mathrm{th}$ with no free tuning parameters so the total false-dismissal probability at $\rho = \rho_\mathrm{th}$ stays below $\alpha$ (Table~\ref{tab:presets})~\cite{Nitz:2026yol}. At the initial stage, evaluating one shared filter across groups of $G = 2$--$4$ nearby Stage-3 filters (with $\gamma_0$ lowered slightly for intra-group mismatch) cuts Stage-3 checks to $\sim 39\%$ ($19\%$ fast) per template and rejects $98\%$ of quiet blocks immediately [Figs.~\ref{fig:screening_coinc}(a) and \ref{fig:screening_coinc}(b)].

\begin{figure}[!t]
  \centering
  \includegraphics[width=\columnwidth]{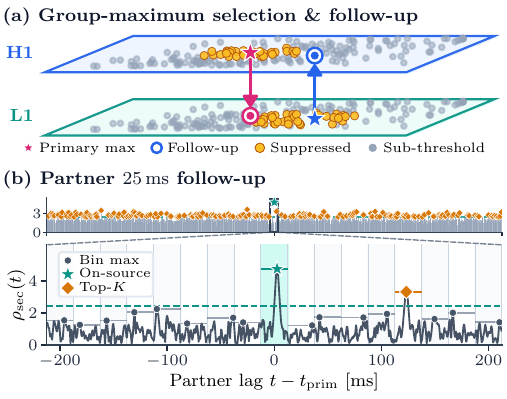}
  \vspace{-1.4em}
  \caption{A schematic of initial candidate identification and follow-up in other detectors~(a) and the follow-up process itself~(b). The loudest trigger from each detector (stars) causes a follow-up to occur in the other detector for the same template while other triggers (orange) are discarded. This follow-up calculates both the on-source astrophysical trigger and the background at the same time using $25\,\mathrm{ms}$ bins. The loudest $200$ bins (orange diamonds) are kept, which creates an effective secondary-detector SNR threshold (teal dashed).}
  \label{fig:partner_followup}
  \vspace{-0.4em}
\end{figure}

\begin{figure}[!t]
  \centering
  \includegraphics[width=\columnwidth]{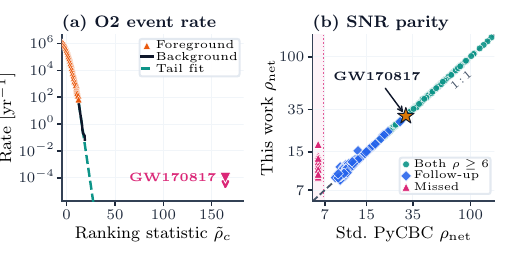}
  \vspace{-1.4em}
  \caption{(a)~The cumulative event rate versus PyCBC's ranking statistic $\tilde{\rho}_c$~\cite{Nitz:2017svb,Davies:2020tsx,Nitz:2020oeq}, showing GW170817 (pink upper-limit marker), remaining foreground (orange), measured background (black), and exponential tail fit (teal dashed)~\cite{CabournDavies:2022par}.
  (b)~The recovered network SNR $\rho_\mathrm{net}$ for simulated BNS signals versus standard PyCBC. Coincidences are shown where both detectors trigger (teal, $\min\rho \ge 6$) or partner follow-up is required by our analysis (blue, $\min\rho < 6$). Signals missed by standard PyCBC's $\rho \ge 4$ threshold are also shown (left-margin triangles).}
  \label{fig:o2_parity}
  \vspace{-0.4em}
\end{figure}

When a candidate passes single-detector checks in one detector [Fig.~\ref{fig:partner_followup}(a)], we correlate that exact Stage-3 filter against the partner detector's cached Stage-2 output over a $25\,\mathrm{s}$ span ($\pm 12.5\,\mathrm{s}$) divided into $1{,}000$ bins of $25\,\mathrm{ms}$ [Fig.~\ref{fig:partner_followup}(b); fast span in Table~\ref{tab:presets}]. The central bin ($\pm 12.5\,\mathrm{ms}$) covers the $10\,\mathrm{ms}$ H1--L1 light-travel time, while the remaining $999$ ($99$ fast) off-source bins sample time-shifted coincidences (windows near segment edges shift inward in $25\,\mathrm{ms}$ steps to stay inside valid data). Recording the $200$ loudest bins ($20$ fast) per follow-up recovers weak companions down to $\rho_\mathrm{sec} \approx 2.5$ alongside $\sim 10^3$ background shifts. In larger networks, Virgo remains $\sim 3$--$4\times$ less sensitive than LIGO~\cite{KAGRA:2013rdx} and needs only follow-up. For next-generation networks~\cite{Punturo:2010zza,Evans:2021gyd}, LIGO-India is likewise subdominant, while nearby Einstein Telescope detectors (even in a $2\times\mathrm{L}$ configuration) can be combined directly during coarse screening. Even with a second Cosmic Explorer, antenna patterns keep thresholds high ($\rho_\mathrm{th} \gtrsim 5.5$).

\section{Signal-Consistency Checks and O2 Verification}
\label{app:o2_parity}

Before evaluating signal-consistency vetoes, primary peaks within each Stage-2 subgroup are clustered over $\pm 1.0\,\mathrm{s}$ sliding windows [retaining the loudest peak per window; Fig.~\ref{fig:partner_followup}(a)]. Around each surviving trigger at time $t_0$, we take a single $2048$-sample ($1.0\,\mathrm{s}$) forward FFT of the local Stage-2 output, multiply by $\tilde{f}_{3,i}^{(b)*}(f)$, and evaluate the power-$\chi^2$ sum across $p = 64$ equal-power frequency bands~\cite{Allen:2004gu}. Because Stages~1--2 already apply the Stage-1 reference, Stage-2 filter, and $1/S_n(f)$ weighting while compressing a matching signal within $< 0.25\,\mathrm{s}$, this $\Delta f = 1\,\mathrm{Hz}$ band sum closely reproduces the full-segment $\chi^2$ test ($\Delta\chi_r^2 \approx 4 \times 10^{-4}\rho^2$). Combining $\chi_r^2$ with local PSD-variation tracking~\cite{Nitz:2020oeq} yields PyCBC's reweighted SNR $\hat{\rho}(\rho, \chi_r^2)$~\cite{Usman:2015kfa} (and supports optional sine-Gaussian vetoes~\cite{Nitz:2017lco} on higher-mass banks). In our O2 configuration, primary triggers with $\hat{\rho} < 5.5$ are discarded before follow-up. During partner-detector follow-up, no signal-consistency cuts discard bins before coincidence. This preserves an unbiased off-source background sample. Instead, $\chi_r^2$ is evaluated on any bin with $\rho_\mathrm{sec} \ge 5.25$ so loud glitches are downweighted via $\hat{\rho}$ during ranking.

Figure~\ref{fig:o2_parity}(a) shows the cumulative foreground and background event rates across our 1-week O2 search around GW170817. Following standard PyCBC practice~\cite{Davies:2020tsx}, loud foreground detections are iteratively excluded when estimating the background rate so astrophysical signals do not contaminate off-source bins. GW170817 is recovered at $\mathrm{IFAR} \ge 10^4\,\mathrm{yr}$ across all configurations, with $\rho_\mathrm{H1} = 18.41$, $\rho_\mathrm{L1} = 24.52$, and ranking statistic $\tilde{\rho}_c = 164.1$ in our conservative preset ($18.38$ and $24.68$ in standard PyCBC). On this $5.36\,\mathrm{d}$ dataset, our procedure collects $14.6\,\mathrm{yr}$ of background ($1.44\,\mathrm{yr}$ fast). This could be extended with an exponential tail fit~\cite{CabournDavies:2022par}. Alternatively, pairing primary triggers with already-computed follow-up bins from nearby templates or other times could extend the empirical background by orders of magnitude at no extra filtering cost (analogous to \texttt{GstLAL}~\cite{Messick:2016aqy,Ewing:2023qqe} and \texttt{MBTA}~\cite{Aubin:2020goo}).

Across simulated BNS injections [Fig.~\ref{fig:o2_parity}(b)], shared detections agree closely with direct FFT filtering, with network SNRs matching to $\sim 1\%$, consistent with the bank match and minor clustering differences. For unequal-SNR signals ($\min\rho \in [4.0, 6.0)$), several coincidences lie slightly above the $1\!:\!1$ line because standard PyCBC requires the exact same template to exceed $\rho \ge 4.0$ independently in both detectors. When noise dips below $4.0$ in the weaker detector, standard PyCBC falls back to a suboptimal template.
\setlength{\textfloatsep}{20pt plus 2pt minus 4pt}
\setlength{\floatsep}{12pt plus 2pt minus 2pt}

\setcounter{topnumber}{2}

%% file: supplement.tex
\onecolumngrid
\clearpage
\begin{center}
  \textbf{\large Supplemental Material: Thousandfold Faster Searches via Screened Multiplicative Matched Filtering}\\[0.5em]
  {\normalsize Keisi Kacanja and Alexander H.\ Nitz}\\
  {\small\itshape Department of Physics, Syracuse University, Syracuse, New York 13244, USA}
\end{center}
\vspace{0.1em}
\twocolumngrid

\setcounter{secnumdepth}{2}
\setcounter{section}{0}
\setcounter{equation}{0}
\setcounter{figure}{0}
\setcounter{table}{0}
\renewcommand{\thesection}{S\arabic{section}}
\renewcommand{\thesubsection}{\thesection.\arabic{subsection}}
\makeatletter\renewcommand{\p@subsection}{}\makeatother
\renewcommand{\theequation}{S\arabic{equation}}
\renewcommand{\thefigure}{S\arabic{figure}}
\renewcommand{\thetable}{S\Roman{table}}
\renewcommand{\theHsection}{S\arabic{section}}
\renewcommand{\theHsubsection}{S\arabic{section}.\arabic{subsection}}
\renewcommand{\theHequation}{S\arabic{equation}}
\renewcommand{\theHfigure}{S\arabic{figure}}
\renewcommand{\theHtable}{S\arabic{table}}

\section{Benchmark Task, Shared Symbols, and Cost Model}
\label{sec:supp_benchmark}

Published gravitational-wave search benchmarks span different template-bank sizes, low-frequency cutoffs, detector networks, and hardware generations. To compare methods on equal footing, we normalize both algorithmic operation counts and measured search speeds to one common benchmark task (Table~\ref{tab:supp_symbols}). Throughout, $\dot{F}$ denotes the algorithmic cost in $\mathrm{GFLOP/s_\mathrm{data}}$ ($10^9$ floating-point operations required per second of analyzed strain data, rather than per wall-clock second). Our common benchmark specifies:
\begin{enumerate}\setlength{\topsep}{2pt}\setlength{\itemsep}{1pt}\setlength{\parskip}{0pt}
  \item \textbf{Data stream:} One second of coincident strain from $N_d = 2$ detectors (H1 and L1) sampled at $f_s = 2048\,\mathrm{Hz}$ ($1024\,\mathrm{Hz}$ Nyquist) starting at $f_\mathrm{low} = 20\,\mathrm{Hz}$, where binary neutron star (BNS) signals span up to $275\,\mathrm{s}$. For \texttt{MBTA}, which filters its high-frequency band at $4096\,\mathrm{Hz}$, we report its native $4096\,\mathrm{Hz}$ cost (Sec.~\ref{sec:supp_mbta}).
  \item \textbf{Template bank:} $N_T = 10^5$ aligned-spin ($|\chi_{1z,2z}| \le 0.4$) BNS waveforms at minimal match $0.97$, corresponding to $2 N_T = 2 \times 10^5$ real phase filters (sine and cosine). Because \texttt{Aframe-BNS} does not use templates, we report a range from its raw evaluation cost to a cost scaled by the size of its parameter space relative to a $10^5$-template bank (Sec.~\ref{sec:supp_aframe}).
  \item \textbf{Background estimation:} We assume the equivalent of at least $N_\mathrm{slides} = 100$ relative time shifts ($100\times$ the foreground livetime), or the pipeline's published analytic background model where applicable. This matches the $100$-shift benchmark of Ref.~\cite{Chu:2020pjv} and is comparable to Refs.~\cite{Marx:2025jol,Gupta:2026paz}.
\end{enumerate}

\begin{table}[b]
\scriptsize
\caption{Shared symbols and benchmark constants used across Eqs.~\eqref{eq:supp_roofline}--\eqref{eq:supp_thiswork}.}
\label{tab:supp_symbols}
\begin{ruledtabular}
\begin{tabular}{lll}
Symbol & Value & Meaning \\
\colrule
$N_d$ & $2$ (H1, L1) & Number of detectors \\
$N_T$ & $10^5$ & Complex templates ($2N_T$ real) \\
$f_s$ & $2048\,\mathrm{Hz}$ & Full data sample rate \\
$N_\mathrm{slides}$ & $100$ ($100\times$ livetime) & Background time shifts \\
$N_\mathrm{blk},\, T_\mathrm{val}$ & Per method & Block size \& valid span \\
$C_\mathrm{FFT}(N)$ & $4\text{--}5\,N\log_2 N$ & FLOPs / complex FFT~\cite{Frigo:2005zln} \\
$\dot{F}_\mathrm{I}\text{--}\dot{F}_\mathrm{IV}$ & Tables~\ref{tab:method_comparison}--\ref{tab:cost_breakdown} & Phase I--IV costs $[\mathrm{GFLOP/s_\mathrm{data}}]$ \\
\end{tabular}
\end{ruledtabular}
\end{table}

We use standard real operation counts throughout~\cite{Frigo:2005zln}: $6\,\mathrm{FLOPs}$ per complex multiply-add ($4$ multiplies and $2$ additions), $2\,\mathrm{FLOPs}$ per complex addition, $3\,\mathrm{FLOPs}$ per squared magnitude $|z|^2 = (\mathrm{Re}\,z)^2 + (\mathrm{Im}\,z)^2$, and $2 M K P\,\mathrm{FLOPs}$ for a real $(M \times K)(K \times P)$ matrix product. A complex $N$-point FFT requires between $C_\mathrm{FFT}^\mathrm{SR}(N) = 4 N \log_2 N - 6 N + 8$ (split-radix) and $C_\mathrm{FFT}^\mathrm{R2}(N) = 5 N \log_2 N$ (radix-2) operations, and a real-valued FFT takes half as many operations as a complex FFT of the same length.

Every search pipeline's cost per analyzed second decomposes into the same four stages, $\dot{F} = \dot{F}_\mathrm{I} + \dot{F}_\mathrm{II} + \dot{F}_\mathrm{III} + \dot{F}_\mathrm{IV}$ (Tables~\ref{tab:method_comparison} and \ref{tab:cost_breakdown}):
\begin{itemize}\setlength{\topsep}{2pt}\setlength{\itemsep}{1pt}\setlength{\parskip}{0pt}
  \item \textbf{Phase~I ($\dot{F}_\mathrm{I}$, Shared front-end):} Conditioning the data and running any shared decomposition whose cost grows more slowly than $N_T$, such as forward data FFTs, sub-band FFTs, SVD basis filters, wavelet transforms, trial chirp-mass channels, or Stages~1 and~2 of our factorized bank.
  \item \textbf{Phase~II ($\dot{F}_\mathrm{II}$, Template or model evaluation):} Computing or rebuilding individual template SNR time series and finding peaks (or evaluating the neural network in machine-learning searches).
  \item \textbf{Phase~III ($\dot{F}_\mathrm{III}$, Signal consistency):} Testing candidate peaks against expected waveform behavior via frequency-band $\chi^2$ tests, autocorrelation checks ($\xi^2$), or coherent residuals.
  \item \textbf{Phase~IV ($\dot{F}_\mathrm{IV}$, Coincidence and background):} Matching candidates across detectors, following up second-detector signals, and evaluating $N_\mathrm{slides} = 100$ background time shifts.
\end{itemize}

\begin{figure*}[t]
  \centering
  \includegraphics[width=0.95\textwidth]{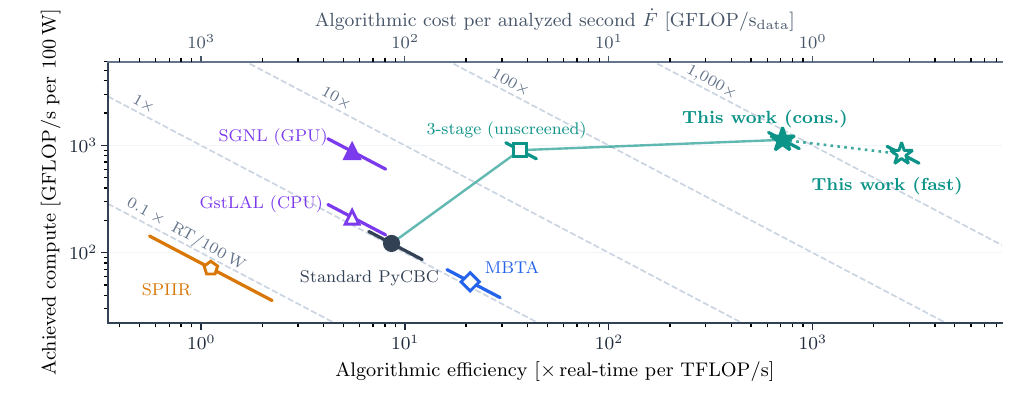}
  \vspace{-1.2em}
  \caption{Algorithmic efficiency (bottom axis) and operation cost per analyzed second $\dot{F}$ (top axis) versus achieved hardware compute per $100\,\mathrm{W}$ of processor power (vertical axis; Eq.~\eqref{eq:supp_roofline} and Table~\ref{tab:method_comparison}) across full-sensitivity $20\,\mathrm{Hz}$ BNS matched-filter pipelines. Dashed diagonals indicate constant wall-clock search speed ($\times\,\mathrm{real\text{-}time}$ per $100\,\mathrm{W}$), and short diagonal bars span operation-count ranges (Table~\ref{tab:cost_breakdown}). The teal curve traces the progression on the same $16$-core CPU from standard PyCBC to unscreened three-stage factorization and our conservative and fast presets. \texttt{Aframe-BNS} recovers lower $20\,\mathrm{Hz}$ BNS volume due to input-window truncation and is compared in Fig.~\optref{fig:speedup_frontier}{4}(b), Table~\ref{tab:method_comparison}, and Sec.~\ref{sec:supp_aframe}.}
  \label{fig:power_throughput}
\end{figure*}

Wall-clock search speed ($\times\,\mathrm{real\text{-}time}$, in seconds of data analyzed per wall-clock second) is set by two factors: the algorithmic cost $\dot{F}$ required per second of data, and the wall-clock compute rate $\dot{F}_\mathrm{hw}$ sustained by a processor of rated power $P_\mathrm{TDP}$. Normalizing to $100\,\mathrm{W}$ of processor power separates these two contributions:
\begin{equation}
  S_{100\,\mathrm{W}}
  = \underbrace{\left(\frac{1\,\mathrm{TFLOP/s}}{\dot{F}}\right)}_{\substack{\text{algorithmic efficiency} \\ [\times\,\mathrm{RT}\text{ per }\mathrm{TFLOP/s}]}}
    \times
    \underbrace{\left(\frac{\dot{F}_\mathrm{hw}\,[\mathrm{TFLOP/s}]}{P_\mathrm{TDP} / 100\,\mathrm{W}}\right)}_{\substack{\text{achieved compute} \\ [\mathrm{TFLOP/s}\text{ per }100\,\mathrm{W}]}} .
\label{eq:supp_roofline}
\end{equation}
The first factor in Eq.~\eqref{eq:supp_roofline} [proportional to the relative algorithmic efficiency in Fig.~\optref{fig:speedup_frontier}{4}(b)] is plotted horizontally in Fig.~\ref{fig:power_throughput}, and the second is plotted vertically (Table~\ref{tab:method_comparison}). Calculations that perform only $\sim 1$ operation per byte read from main memory, such as million-point FFTs or scattered table lookups, stall on memory transfers and reach only a few percent of peak processor compute. Calculations whose working arrays fit inside processor cache, or execute as dense matrix multiplications on GPUs, sustain a large fraction of peak compute.

Existing BNS searches occupy three distinct regimes in Fig.~\ref{fig:power_throughput} and Table~\ref{tab:method_comparison} (other compact-binary and burst pipelines are summarized in Sec.~\ref{sec:supp_other}). Frequency-domain FFT pipelines (\texttt{FINDCHIRP}~\cite{Allen:2005fk,Usman:2015kfa} and two-band \texttt{MBTA}~\cite{Adams:2015ulm,Aubin:2020goo,Allene:2025saz}) require moderate operation counts, but million-point transforms and scattered band combinations stall on main-memory access and use only a small fraction of peak CPU compute. Linear SVD and recursive time-domain pipelines (\texttt{GstLAL}/\texttt{SGNL}~\cite{Cannon:2011vi,Ewing:2023qqe,Huang:2024mwa,Huang:2025pkd} and \texttt{SPIIR}~\cite{Hooper:2011rb,Chu:2020pjv}) perform substantially more arithmetic because they reconstruct every template time series continuously at the full sample rate. High-bandwidth GPU memory improves \texttt{SGNL}'s hardware throughput~\cite{Huang:2024mwa}, though its operation count remains unchanged. The neural-network search \texttt{Aframe-BNS}~\cite{Gupta:2026paz} evaluates cheaply on a single unshifted pass, but combining detectors prior to thresholding forces its multi-detector network to re-evaluate every background time shift. In our approach, compressing Stage-3 filters below $0.25\,\mathrm{s}$ reduces transform arithmetic and fits $1\,\mathrm{s}$ blocks inside CPU cache, moving both rightward and upward in Fig.~\ref{fig:power_throughput}. Coarse-to-fine frequency screening then eliminates nearly all remaining Stage-3 evaluations.

\begin{table*}[t]
\scriptsize
\caption{Algorithmic operation cost per analyzed second ($\mathrm{GFLOP/s_\mathrm{data}}$), achieved hardware compute and search speed per $100\,\mathrm{W}$ of rated processor power, background scaling, and relative $20\,\mathrm{Hz}$ BNS sensitive volume on the two-detector, $10^5$-template $20\,\mathrm{Hz}$ BNS benchmark with $N_\mathrm{slides} = 100$ background shifts. Sensitive volume is normalized to $100\%$ for standard PyCBC ($\min\rho \ge 4.0$) on O2 injections. Because the A100 GPU and Ryzen CPU sustain comparable single-precision (FP32) compute per $100\,\mathrm{W}$, throughput-per-watt differences primarily reflect algorithmic operation counts rather than chip generation. Both unshifted (``no bg'') and $100\times$ background rows are shown for \texttt{Aframe-BNS} to illustrate $\mathcal{O}(N_\mathrm{slides})$ background scaling. Phase-by-phase breakdowns and derivations are given in Table~\ref{tab:cost_breakdown} and Sec.~\ref{sec:supp_pipelines}.}
\label{tab:method_comparison}
\begin{ruledtabular}
\begin{tabular}{llccccc}
Pipeline & Hardware ($P_\mathrm{TDP}$) & Cost & Comp.\ $/100\,\mathrm{W}$ & $\mathrm{RT}/100\,\mathrm{W}$ & Bg Scaling & BNS Sens. \\
 & & $[\mathrm{GFLOP/s_\mathrm{data}}]$ & $[\mathrm{GFLOP/s}]$ & & & \\
\colrule
Standard PyCBC~\cite{Usman:2015kfa,Davies:2020tsx} & Ryzen AI Max+ 395 ($120\,\mathrm{W}$) & $82$--$150$ & $86$--$157$ & $1.05\times$ & Decoupled, $\mathcal{O}(1)$ & $100\%$ \\
\texttt{MBTA} (2-band)~\cite{Adams:2015ulm,Aubin:2020goo,Allene:2025saz} & $4 \times$ Xeon 6242 ($600\,\mathrm{W}$)$^a$ & $34$--$62$$^a$ & $30$--$87$ & $0.9$--$1.4\times$$^a$ & Decoupled, $\mathcal{O}(1)$ & $98$--$100\%$$^a$ \\
\texttt{GstLAL}/\texttt{SGNL} (CPU)~\cite{Cannon:2011vi,Ewing:2023qqe,Huang:2024mwa} & $2 \times$ EPYC 7313 ($310\,\mathrm{W}$)$^b$ & $124$--$238$ & $140$--$280$ & $1.2$--$2.6\times$$^b$ & Analytic $\mathcal{L}(\rho,\xi^2)$ & $99$--$100\%$ \\
\texttt{SGNL} (GPU)~\cite{Huang:2024mwa,Huang:2025pkd} & A100 GPU ($400\,\mathrm{W}$)$^b$ & $124$--$238$ & $600$--$1{,}150$ & $4.8$--$10.6\times$$^b$ & Analytic $\mathcal{L}(\rho,\xi^2)$ & $99$--$100\%$ \\
\texttt{SPIIR} (GPU)~\cite{Hooper:2011rb,Chu:2020pjv} & $103 \times$ GTX 1050Ti ($75\,\mathrm{W}$)$^c$ & $447$--$1{,}784$ & $36$--$143$ & $0.08\times$$^c$ & Sky grid, $\mathcal{O}(N_\mathrm{slides})$ & $94$--$97\%$ \\
\texttt{Aframe-BNS} (no bg)~\cite{Gupta:2026paz} & A30 GPU ($165\,\mathrm{W}$, $4\,\mathrm{Hz}$)$^d$ & $9.6$--$28$$^d$ & $2{,}400$--$2{,}750$ & $96$--$273\times$$^d$ & None (no bg) & $35$--$70\%$$^d$ \\
\texttt{Aframe-BNS} ($100\times$ bg)~\cite{Gupta:2026paz} & A30 GPU ($165\,\mathrm{W}$, $4\,\mathrm{Hz}$)$^d$ & $880$--$2{,}520$$^d$ & $2{,}400$--$2{,}750$ & $1.0$--$2.7\times$$^d$ & Coupled, $\mathcal{O}(N_\mathrm{slides})$ & $35$--$70\%$$^d$ \\
\colrule
3-stage unscreened & Ryzen AI Max+ 395 ($120\,\mathrm{W}$) & $22.6$--$31.9$ & $749$--$1{,}057$ & $33.1\times$ & $10^3$ bins, $\mathcal{O}(1)$ & $100$--$104\%$ \\
\textbf{This work (conservative)} & \textbf{Ryzen AI Max+ 395 ($120\,\mathrm{W}$)} & $\mathbf{1.16}$--$\mathbf{1.64}$ & $\mathbf{932}$--$\mathbf{1{,}318}$ & $\mathbf{804\times}$ & $\mathbf{10^3}$ \textbf{bins,} $\mathbf{\mathcal{O}(1)}$ & $\mathbf{100}$--$\mathbf{104\%}$ \\
\textbf{This work (fast)} & \textbf{Ryzen AI Max+ 395 ($120\,\mathrm{W}$)} & $\mathbf{0.30}$--$\mathbf{0.43}$ & $\mathbf{682}$--$\mathbf{978}$ & $\mathbf{2{,}273\times}$ & $\mathbf{10^2}$ \textbf{bins,} $\mathbf{\mathcal{O}(1)}$ & $\mathbf{98}$--$\mathbf{103\%}$ \\
\end{tabular}
\end{ruledtabular}
\vspace{-0.4em}
\begin{flushleft}
\scriptsize
$^a$\texttt{MBTA} filters its upper frequency band at $4096\,\mathrm{Hz}$ rather than $2048\,\mathrm{Hz}$ (using $2048\,\mathrm{Hz}$ would lower its operation cost to $18$--$33\,\mathrm{GFLOP/s_\mathrm{data}}$). Reported speeds span its published O3~\cite{Aubin:2020goo} and O4a~\cite{Allene:2025saz} benchmarks (Sec.~\ref{sec:supp_mbta}).\\
$^b$Reference~\cite{Huang:2024mwa} benchmarked shorter $73\,\mathrm{s}$ waveforms ($\mathcal{M}_c \ge 6\,M_\odot$) rather than $275\,\mathrm{s}$ BNS waveforms. The lower speed scales their measurement to $20\,\mathrm{Hz}$ BNS durations, while the upper speed reports their unscaled number directly (using 16-bit floating-point mode on GPU, versus $7.7\times$ in 32-bit; Sec.~\ref{sec:supp_lloid}).\\
$^c$Power is counted for the GPUs alone; including the host CPUs in Ref.~\cite{Chu:2020pjv} lowers the speed per $100\,\mathrm{W}$ to $0.04\times$ (Sec.~\ref{sec:supp_spiir}).\\
$^d$Evaluated four times per second of data ($0.25\,\mathrm{s}$ window step~\cite{Marx:2024wjt,Marx:2025jol}) using the network of Ref.~\cite{Gupta:2026paz}. Because \texttt{Aframe-BNS} does not use templates, the cost range spans from a single network's cost up to the cost scaled to match the parameter-space coverage of $10^5$ templates (Sec.~\ref{sec:supp_aframe}).
\end{flushleft}
\vspace{-0.6em}
\end{table*}

\section{Operation Counts and Hardware Speeds by Method}
\label{sec:supp_pipelines}

\subsection{Direct Frequency-Domain FFT (\texttt{FINDCHIRP} / Standard PyCBC)}
\label{sec:supp_findchirp}

Standard FFT pipelines~\cite{Allen:2005fk,Usman:2015kfa,Nitz:2018imz,Davies:2020tsx} process continuous $20\,\mathrm{Hz}$ strain in overlapping $512\,\mathrm{s}$ segments ($N_\mathrm{blk} = 2^{20}$ samples at $f_s = 2048\,\mathrm{Hz}$). For $20\,\mathrm{Hz}$ BNS searches, discarding $304\,\mathrm{s}$ of segment padding and filter wrap-around leaves $T_\mathrm{val} = 208\,\mathrm{s}$ of valid output per segment~\cite{Allen:2005fk,Usman:2015kfa,Nitz:2018imz} (shorter higher-mass waveforms retain a larger valid fraction). Each data segment is Fourier-transformed once and shared across the bank. Every template then requires a full inverse FFT, $K_\mathrm{band} = (f_\mathrm{high} - f_\mathrm{low}) \times 512\,\mathrm{s} \approx 4.0 \times 10^5$ complex frequency multiplies, and a full-rate $|z(t)|^2$ peak scan:
\begin{equation}
\begin{aligned}
  \dot{F}_\mathrm{FFT}
  &= \underbrace{N_d N_T \frac{C_\mathrm{FFT}(N_\mathrm{blk})}{T_\mathrm{val}}}_{\substack{\text{Phase II: inverse FFTs} \\ N_\mathrm{blk}=2^{20},\; T_\mathrm{val}=208\,\mathrm{s}~\text{\cite{Usman:2015kfa,Nitz:2018imz}} \\ \mathbf{74.6\text{--}100.8\,\mathrm{GFLOP/s_\mathrm{data}}}}} \\
  &\quad
   + \underbrace{N_d N_T \frac{6 K_\mathrm{band}}{T_\mathrm{val}}}_{\substack{\text{Phase II: freq.\ mult.} \\ K_\mathrm{band}\approx 4.0\times 10^5~\text{\cite{Allen:2005fk}} \\ \mathbf{2.3\,\mathrm{GFLOP/s_\mathrm{data}}}}}
   + \underbrace{3 N_d N_T f_s}_{\substack{\text{Phase II: }|z|^2\text{ scan} \\ f_s=2048\,\mathrm{Hz} \\ \mathbf{1.2\,\mathrm{GFLOP/s_\mathrm{data}}}}} \\
  &\quad
   + \underbrace{\dot{F}_\mathrm{III}}_{\substack{64\text{--}100\text{-band }\chi^2~\text{\cite{Allen:2004gu,Usman:2015kfa}} \\ \mathbf{4.0\text{--}45\,\mathrm{GFLOP/s_\mathrm{data}}}}}
   + \underbrace{\dot{F}_\mathrm{IV}}_{\substack{100\text{ shifts} \\ \mathbf{<0.01\,\mathrm{GFLOP/s_\mathrm{data}}}}} .
\end{aligned}
\label{eq:supp_findchirp}
\end{equation}
Because single-detector peaks are extracted prior to coincidence, background time shifts compare short trigger lists at negligible cost. However, each $2^{20}$-point complex buffer occupies $8.4\,\mathrm{MB}$, exceeding per-core cache, and streams from main memory at $\sim 1.5\,\mathrm{FLOPs/byte}$. On our 16-core $120\,\mathrm{W}$ Ryzen CPU ($\sim 180\,\mathrm{GB/s}$ memory bandwidth), main-memory bandwidth caps compute at $\sim 5\%$ of single-precision peak (Table~\ref{tab:method_comparison}).

\begin{table*}[t]
\scriptsize
\caption{Algorithmic operation costs ($\mathrm{GFLOP/s_\mathrm{data}}$) across Phases~I--IV per second of analyzed two-detector ($N_d = 2$) data ($f_\mathrm{low} = 20\,\mathrm{Hz}$, $f_s = 2048\,\mathrm{Hz}$) normalized to the $N_T = 10^5$ aligned-spin $20\,\mathrm{Hz}$ BNS benchmark with $N_\mathrm{slides} = 100$ background shifts. Ranges reflect the implementation choices and published operating configurations of each pipeline, as detailed in Sec.~\ref{sec:supp_pipelines}.}
\label{tab:cost_breakdown}
\begin{ruledtabular}
\begin{tabular}{lcccccl}
Method / Pipeline & Phase I ($\dot{F}_\mathrm{I}$) & Phase II ($\dot{F}_\mathrm{II}$) & Phase III ($\dot{F}_\mathrm{III}$) & Phase IV ($\dot{F}_\mathrm{IV}$) & Total & Primary Sources \\
 & \multicolumn{5}{c}{$[\mathrm{GFLOP/s_\mathrm{data}}]$} & \\
\colrule
\texttt{FINDCHIRP} / PyCBC & $<0.01$--$0.34$ & $78.1$--$104.4$ & $4.0$--$45.0$ & $<0.01$ & $82$--$150$ & Refs.~\cite{Allen:2005fk,Usman:2015kfa,Allen:2004gu,Nitz:2017lco} \\
\texttt{MBTA} (2-band, $4096\,\mathrm{Hz}$) & $20.9$--$37.5$ & $12.3$--$22.9$ & $0.5$--$1.1$ & $<0.01$ & $34$--$62$$^a$ & Eq.~(1)~\cite{Adams:2015ulm}; Tab.~2~\cite{Aubin:2020goo}; \cite{Allene:2025saz} \\
\texttt{GstLAL} \& \texttt{SGNL} (SVD) & $2.0$--$90.1$ & $120$--$145$ & $2.1$--$2.5$ & $0.15$ & $124$--$238$ & Eq.~(11)~\cite{Cannon:2011vi}; \cite{Ewing:2023qqe}; Eqs.~(5--10)~\cite{Huang:2025pkd} \\
\texttt{SPIIR} (time-domain) & $0.05$ & $430$--$1{,}720$ & $1.7$--$8.4$$^b$ & $15$--$55$$^b$ & $447$--$1{,}784$$^b$ & Eqs.~(8--15)~\cite{Chu:2020pjv}; Eq.~(35)~\cite{Hooper:2011rb} \\
\texttt{Aframe-BNS} (no bg) & $0.94$--$2.7$$^c$ & $8.7$--$25$$^c$ & $0$ & $0$ (no bg) & $9.6$--$28$$^c$ & Eqs.~(1--4), Sec.~V~\cite{Gupta:2026paz}; \cite{He:2015wrn} \\
\texttt{Aframe-BNS} ($100\times$ bg) & $0.94$--$2.7$$^c$ & $8.7$--$25$$^c$ & $0$ & $871$--$2{,}490$$^d$ & $880$--$2{,}520$$^d$ & Eq.~(4), Sec.~V.A~\cite{Gupta:2026paz} \\
\colrule
3-stage unscreened & $0.10$--$0.14$ & $22.4$--$31.8$ & $0.008$ & $0.014$ & $22.6$--$31.9$ & This work (screening off) \\
\textbf{This work (conservative)} & $\mathbf{0.10}$--$\mathbf{0.14}$ & $\mathbf{1.04}$--$\mathbf{1.49}$ & $\mathbf{0.008}$ & $\mathbf{0.014}$ & $\mathbf{1.16}$--$\mathbf{1.64}$ & \textbf{This work; Ref.~\cite{Nitz:2026yol}} \\
\textbf{This work (fast)} & $\mathbf{0.05}$--$\mathbf{0.07}$ & $\mathbf{0.25}$--$\mathbf{0.37}$ & $\mathbf{<0.001}$ & $\mathbf{0.001}$ & $\mathbf{0.30}$--$\mathbf{0.43}$ & \textbf{This work; Ref.~\cite{Nitz:2026yol}} \\
\end{tabular}
\end{ruledtabular}
\vspace{-0.4em}
\begin{flushleft}
\scriptsize
$^a$\texttt{MBTA} filters its upper frequency band at $4096\,\mathrm{Hz}$; filtering at $2048\,\mathrm{Hz}$ would reduce the total cost to $18$--$33\,\mathrm{GFLOP/s_\mathrm{data}}$ (Sec.~\ref{sec:supp_mbta}).\\
$^b$Includes the cost of repeating autocorrelation checks and sky-grid maximization across $N_\mathrm{slides} = 100$ background time shifts~\cite{Chu:2020pjv} (Sec.~\ref{sec:supp_spiir}).\\
$^c$Evaluated four times per second of data ($0.25\,\mathrm{s}$ window step~\cite{Marx:2024wjt,Marx:2025jol}); the range spans from the raw single-network cost to the cost scaled to match the parameter-space coverage of $10^5$ templates (Sec.~\ref{sec:supp_aframe}).\\
$^d$Because both detectors are combined inside the neural network, channel selection and ResNet-34 evaluation must be repeated for each of the $N_\mathrm{slides} = 100$ background time shifts (Sec.~\ref{sec:supp_aframe}).
\end{flushleft}
\vspace{-0.6em}
\end{table*}

\subsection{Two-Band Frequency-Domain Filtering (\texttt{MBTA})}
\label{sec:supp_mbta}

\texttt{MBTA}~\cite{Adams:2015ulm,Aubin:2020goo,Allene:2025saz} splits each waveform at $80\,\mathrm{Hz}$ into a low-frequency band ($[f_\mathrm{low}, 80]\,\mathrm{Hz}$, sampled at $256\,\mathrm{Hz}$) and a shorter high-frequency band ($[80, 2048]\,\mathrm{Hz}$, sampled at $f_{s,\mathrm{HF}} = 4096\,\mathrm{Hz}$). Each narrower band requires fewer sub-templates ($r_\mathrm{LF} N_T$ and $r_\mathrm{HF} N_T$) than the full bank. However, Phase~II must still reassemble all $N_T$ full-band SNR time series by shifting, phase-rotating, and summing pairs of low- and high-frequency outputs~\cite{Adams:2015ulm}:
\begin{equation}
  z_\mathrm{full}(t) = z_\mathrm{LF}(t) + e^{i\Delta\phi}\, z_\mathrm{HF}(t + \Delta t) .
  \label{eq:supp_mbta_vt}
\end{equation}
Summing sub-band FFTs ($N_\mathrm{blk} = 2^{16}$ in both bands) and time-domain recombination gives the cost per analyzed second
\begin{equation}
\begin{aligned}
  \dot{F}_\mathrm{MBTA}
  &= \underbrace{N_d N_T \!\left(
       \frac{r_\mathrm{LF} C_\mathrm{LF}}{T_\mathrm{val,LF}}
       + \frac{r_\mathrm{HF} C_\mathrm{HF}}{T_\mathrm{val,HF}}
     \right)}_{\substack{\text{Phase I: sub-band FFTs} \\ r_\mathrm{LF}=0.35\text{--}0.42,\; r_\mathrm{HF}=0.10\text{--}0.13~\text{\cite{Aubin:2020goo}} \\ T_\mathrm{val,LF}=160\text{--}192\,\mathrm{s},\; T_\mathrm{val,HF}=4\,\mathrm{s} \\ \mathbf{20.9\text{--}37.5\,\mathrm{GFLOP/s_\mathrm{data}}}}} \\
  &\quad
   + \underbrace{N_d N_T f_{s,\mathrm{HF}} c_\mathrm{keep} C_\mathrm{comb}}_{\substack{\text{Phase II: interp.\ + sum at }4096\,\mathrm{Hz} \\ c_\mathrm{keep}\approx 1,\; C_\mathrm{comb}=15\text{--}28\,\mathrm{FLOPs}~\text{\cite{Adams:2015ulm}} \\ \mathbf{12.3\text{--}22.9\,\mathrm{GFLOP/s_\mathrm{data}}}}} \\
  &\quad
   + \underbrace{\dot{F}_\mathrm{III} + \dot{F}_\mathrm{IV}}_{\substack{\text{auto-}\chi^2\text{ + coincidence}~\text{\cite{Aubin:2020goo,Allene:2025saz}} \\ \mathbf{0.5\text{--}1.1\,\mathrm{GFLOP/s_\mathrm{data}}}}} .
\end{aligned}
\label{eq:supp_mbta}
\end{equation}
Here $r_\mathrm{LF}$ and $r_\mathrm{HF}$ are the fractions of low- and high-frequency sub-templates relative to $N_T$, scaled from Table~2 of Ref.~\cite{Aubin:2020goo} to our $20\,\mathrm{Hz}$, $|\chi_{1z,2z}| \le 0.4$ parameter space. Because the time offset $\Delta t$ between bands varies continuously across templates rather than landing on $256\,\mathrm{Hz}$ grid points, Phase~II must interpolate $z_\mathrm{LF}$, rotate phase, sum both phases, and scan $|z_\mathrm{full}|^2$ at every sample. Although \texttt{MBTA} can skip combining sub-bands when single-band SNR remains low across a multi-second block~\cite{Adams:2015ulm}, noise maxima over multi-second windows rarely stay below threshold, so nearly all blocks are combined ($c_\mathrm{keep} \approx 1$). Even though \texttt{MBTA} requires fewer floating-point operations than direct FFTs, gathering $10^5$ pairs of low- and high-frequency arrays from separate memory buffers keeps O3 and O4a CPU benchmarks~\cite{Aubin:2020goo,Allene:2025saz} memory-bound (Table~\ref{tab:method_comparison}). Deployed O4 runs raise the low-frequency cutoff to $24\,\mathrm{Hz}$~\cite{Allene:2025saz}, trading a small loss in BNS range for shorter templates.

\subsection{Time-Sliced SVD Filtering (\texttt{GstLAL} and \texttt{SGNL})}
\label{sec:supp_lloid}

\texttt{GstLAL} and \texttt{SGNL}~\cite{Cannon:2011vi,Messick:2016aqy,Ewing:2023qqe,Huang:2024mwa,Huang:2025pkd} partition templates into $N_\mathrm{sub}$ sub-banks of $500$--$1{,}000$ complex waveforms ($1{,}000$--$2{,}000$ real phase filters). Each waveform is split into time slices $s$ sampled at lower rates $f^s \in \{32, 64, \dots, 2048\}\,\mathrm{Hz}$ early in the inspiral, and each slice is compressed into $L^s$ orthogonal basis filters via singular value decomposition (SVD). Summing across sub-banks, $2 N_T$ real phase streams, and $N_d$ detectors~\cite{Cannon:2011vi,Huang:2025pkd} gives
\begin{equation}
\begin{aligned}
  \dot{F}_\mathrm{SVD}
  &= \underbrace{N_d \sum_{s} N_\mathrm{sub} L^s C_\mathrm{basis}^s}_{\substack{\text{Phase I: basis filtering} \\ \text{FFT: }\mathbf{2.0}\text{ / FIR: }\mathbf{90.1\,\mathrm{GFLOP/s_\mathrm{data}}}~\text{\cite{Cannon:2011vi,Huang:2025pkd}}}} \\
  &\quad
   + \underbrace{4 N_d N_T f_s \bar{L}}_{\substack{\text{Phase II: matrix rebuild} \\ \bar{L}=\sum_s L^s(f^s\!/\!f_s)=54\text{--}57 \\ \mathbf{88\text{--}94\,\mathrm{GFLOP/s_\mathrm{data}}}}} \\
  &\quad
   + \underbrace{2 N_d N_T \sum_{s} f^{s+1} C_\mathrm{up}}_{\substack{\text{Phase II: slice interp.} \\ C_\mathrm{up}=20\text{--}32\,\mathrm{FLOPs}~\text{\cite{Cannon:2011vi,Huang:2025pkd}} \\ \mathbf{32\text{--}52\,\mathrm{GFLOP/s_\mathrm{data}}}}}
   + \underbrace{\dot{F}_\mathrm{III} + \dot{F}_\mathrm{IV}}_{\substack{701\text{-pt }\xi^2\text{ + }\mathcal{L}~\text{\cite{Messick:2016aqy,Huang:2025pkd}} \\ \mathbf{2.3\text{--}2.7\,\mathrm{GFLOP/s_\mathrm{data}}}}} .
\end{aligned}
\label{eq:supp_lloid}
\end{equation}
Even when Phase-I basis filtering uses FFTs, Phase~II must still reconstruct all $2 N_T$ phase streams continuously by multiplying basis outputs by weight matrices and interpolating between sample rates. Because $\bar{L} > \log_2 N_\mathrm{blk}$, this reconstruction exceeds the $\mathcal{O}(\log_2 N_\mathrm{blk})$ per-sample cost of direct FFTs; here $\bar{L} = 54$--$57$ effective modes per sample is evaluated on a representative aligned-spin sub-bank at the SVD tolerance of Refs.~\cite{Ewing:2023qqe,Huang:2025pkd}. In hardware benchmarks, Ref.~\cite{Huang:2024mwa} measured \texttt{GstLAL} and \texttt{SGNL} on shorter $73\,\mathrm{s}$ waveforms ($\mathcal{M}_c \ge 6\,M_\odot$), which require $\sim 2.2\times$ less slice work than full-length $20\,\mathrm{Hz}$ BNS waveforms. In Table~\ref{tab:method_comparison}, the lower end of each speed range scales those measurements down by $2.2\times$ to $20\,\mathrm{Hz}$ BNS durations, while the upper end reports the raw speeds measured on shorter waveforms. On GPUs, throughput is bounded by memory traffic during slice interpolation, reconstruction, and peak finding~\cite{Huang:2024mwa}.

\subsection{Recursive Time-Domain Filtering (\texttt{SPIIR})}
\label{sec:supp_spiir}

\texttt{SPIIR}~\cite{Hooper:2011rb,Chu:2020pjv} approximates each inspiral waveform as a sum of $N_\mathrm{filt} \approx 350$ damped sinusoids. Each recursive filter updates via $y_l[k] = a_1 y_l[k-1] + b_0 x[k - d_l]$ from a time-delayed strain sample $x[k - d_l]$, requiring $12\,\mathrm{FLOPs}$ per update across multi-rate ($\bar{f}_\mathrm{filt} = 512\,\mathrm{Hz}$ average) or full-rate ($2048\,\mathrm{Hz}$) implementations. Because \texttt{SPIIR} combines detectors coherently across a sky grid before thresholding on candidate events, both sky maximization and autocorrelation checks must be repeated on every background time shift~\cite{Chu:2020pjv}:
\begin{equation}
\begin{aligned}
  \dot{F}_\mathrm{SPIIR}
  &= \underbrace{12\, N_d N_T N_\mathrm{filt} \bar{f}_\mathrm{filt}}_{\substack{\text{Phase II: recursive filter updates} \\ N_\mathrm{filt}=350,\; \bar{f}_\mathrm{filt}=512\text{ or }2048\,\mathrm{Hz}~\text{\cite{Hooper:2011rb,Chu:2020pjv}} \\ \mathbf{430\text{--}1{,}720\,\mathrm{GFLOP/s_\mathrm{data}}}}} \\
  &\quad
   + \underbrace{N_\mathrm{slides}\!\left(\dot{f}_{\xi^2} + \dot{f}_\mathrm{sky}\right)}_{\substack{\text{Phases III--IV: }351\text{-pt }\xi^2\text{ + sky grid per shift} \\ N_\mathrm{slides}=100~\text{\cite{Chu:2020pjv}} \\ \mathbf{17\text{--}64\,\mathrm{GFLOP/s_\mathrm{data}}}}} .
\end{aligned}
\label{eq:supp_spiir}
\end{equation}
Reference~\cite{Chu:2020pjv} benchmarked a real-time three-detector, $412{,}000$-template search across $103$ GPUs. Scaling that measurement to our two-detector, $10^5$-template benchmark gives the throughput in Table~\ref{tab:method_comparison}, where GPU performance is limited by scattered memory reads of the delayed samples $x[k - d_l]$.

\subsection{Multi-Detector Neural-Network Search (\texttt{Aframe-BNS})}
\label{sec:supp_aframe}

\texttt{Aframe-BNS}~\cite{Marx:2024wjt,Marx:2025jol,Gupta:2026paz} whitens $8\,\mathrm{s}$ strain windows and removes the leading-order inspiral phase for $100$ trial chirp masses in each detector. It then selects the $10$ channels with the largest combined H1+L1 peak and evaluates a 20-channel 1D ResNet-34~\cite{He:2015wrn} on the final $1.5\,\mathrm{s}$ at window-step rate $f_\mathrm{win}$:
\begin{equation}
\begin{aligned}
  \dot{F}_\mathrm{ML}
  &= \underbrace{f_\mathrm{win} C_\mathrm{chirp}}_{\substack{\text{Phase I: 100 chirp ch.} \\ C_\mathrm{chirp}=0.24\,\mathrm{GFLOPs}~\text{\cite{Gupta:2026paz}} \\ \mathbf{0.94\,\mathrm{GFLOP/s_\mathrm{data}}}\text{ (at }4\,\mathrm{Hz}\text{)}}} \\
  &\quad
   + \underbrace{f_\mathrm{win}(1 + N_\mathrm{slides})\, C_\mathrm{net}}_{\substack{\text{Phases II \& IV: ResNet-34 per shift} \\ C_\mathrm{net}=2.18\,\mathrm{GFLOPs}~\text{\cite{Gupta:2026paz,He:2015wrn}} \\ \mathbf{8.7}\text{ (no bg)}\;\to\;\mathbf{880\,\mathrm{GFLOP/s_\mathrm{data}}}\text{ (100 shifts)}}} .
\end{aligned}
\label{eq:supp_aframe}
\end{equation}
Because pooling and strided layers across each $1.5\,\mathrm{s}$ window are not shift-invariant, offline searches must evaluate overlapping windows independently at $f_\mathrm{win} = 4\,\mathrm{Hz}$ ($0.25\,\mathrm{s}$ step) and repeat the two-detector network across all $N_\mathrm{slides}$ background shifts~\cite{Marx:2024wjt,Marx:2025jol,Gupta:2026paz}. Because \texttt{Aframe-BNS} uses no template bank, we compare the parameter space of its training distribution against our $N_T = 10^5$ benchmark. The outer mass and spin limits of Ref.~\cite{Gupta:2026paz} correspond to a bank of $\approx 9.8 \times 10^4$ templates ($\approx N_T$, requiring no scaling), whereas $95\%$ of its training signals lie in a smaller region covered by $\approx 3.5 \times 10^4$ templates ($2.86\times$ smaller). Spanning both definitions gives the $1.0\times$--$2.86\times$ cost range in Tables~\ref{tab:method_comparison}--\ref{tab:cost_breakdown}.

Within each $8\,\mathrm{s}$ input window, the signal inspiral spans only $\sim 7.5\,\mathrm{s}$ before merger, truncating a $1.4+1.4\,M_\odot$ BNS signal below $\approx 63\,\mathrm{Hz}$ and capping the expected $20\,\mathrm{Hz}$ O2 sensitive volume near $\sim 55\%$. This expectation is consistent with the empirical sensitivity curves reported in Figs.~4 and 5(b) of Ref.~\cite{Gupta:2026paz} once compared on equal livetime: the overlaid GWTC-3 catalog curves~\cite{KAGRA:2021vkt} include $\sim 42\%$ network downtime when at least one detector was offline, whereas the \texttt{Aframe-BNS} curve is evaluated on coincident data alone. Accounting for this duty-cycle factor in their published curves gives $\sim 45\%$--$50\%$ of $20\,\mathrm{Hz}$ matched-filter sensitive volume at $1.4+1.4\,M_\odot$ ($\sim 35\%$--$70\%$ across $1.1$--$2.0\,M_\odot$), matching the analytic SNR cutoff.

\subsection{Three-Stage Factorization and Frequency Screening (This Work)}
\label{sec:supp_thiswork}

Scaling our $171{,}828$-template BNS bank (Table~\optref{tab:presets}{I}) to $N_T = 10^5$ templates (factor $0.582$) gives $N_1 = 37$ Stage-1 reference waveforms ($22$ fast) and $N_2 = 580$ Stage-2 filters ($271$ fast). The $N_T = 10^5$ Stage-3 filters are evaluated on $N_\mathrm{blk} = 2048$ ($1.0\,\mathrm{s}$) blocks, leaving $T_\mathrm{val} = 0.78\,\mathrm{s}$ ($0.82\,\mathrm{s}$ fast) of mean valid output after discarding edge overlap:
\begin{equation}
\begin{aligned}
  \dot{F}_\mathrm{hier}
  &= \underbrace{N_d \frac{N_2 C_\mathrm{rFFT}(N_\mathrm{blk}) + N_T \sum_{k=0}^{3} c_k C_\mathrm{blk}(L_k)}{T_\mathrm{val}}}_{\substack{\text{Phase II: screened in-cache Stage-3 blocks} \\ N_\mathrm{blk}=2048,\; T_\mathrm{val}=0.78\,\mathrm{s},\; c_3\approx 2\text{--}3\times 10^{-4}~\text{\cite{Nitz:2026yol}} \\ \mathbf{1.04\text{--}1.49\,\mathrm{GFLOP/s_\mathrm{data}}}\;\text{(unscreened: }22.4\text{--}31.8\text{)}}} \\
  &\quad
   + \underbrace{\dot{F}_\mathrm{I}(N_1, N_2)}_{\substack{\text{Stages 1--2} \\ N_1=37,\; N_2=580 \\ \mathbf{0.10\text{--}0.14}}}
   + \underbrace{\dot{F}_\mathrm{III}}_{\substack{64\text{-band }\chi^2 \\ \mathbf{0.008}}}
   + \underbrace{\dot{F}_\mathrm{IV}}_{\substack{10^3\text{ bins} \\ \mathbf{0.014\,\mathrm{GFLOP/s_\mathrm{data}}}}} .
\end{aligned}
\label{eq:supp_thiswork}
\end{equation}
Here $C_\mathrm{blk}(L_k)$ is the cost of an $L_k$-point inverse FFT, frequency multiply, and peak scan at screening step $k$. Even with screening disabled ($c_0 = c_1 = c_2 = 0$, $c_3 = 1$ at $L_3 = 2048$), shortening transforms from $2^{20}$ to $2048$ samples cuts arithmetic by $4.3\times$ while fitting $8\,\mathrm{KB}$ block buffers inside CPU cache, raising per-watt compute efficiency $7.4\times$ (Table~\ref{tab:method_comparison}). Enabling coarse-to-fine frequency screening~\cite{Nitz:2026yol} checks each $1.0\,\mathrm{s}$ block at $L_k = f_k \times 1\,\mathrm{s}$ (Table~\optref{tab:presets}{I}) and halts once it falls below threshold. In pure 32-bit float [Fig.~\optref{fig:screening_coinc}{2}(b)], per-template evaluation fractions across the four steps drop to $(c_0, c_1, c_2, c_3) = (0.39, 0.020, 2.4 \times 10^{-3}, 2.0 \times 10^{-4})$ in the conservative preset and $(0.19, 0.021, 2.8 \times 10^{-3}, 1.1 \times 10^{-4})$ in the fast preset, yielding the algorithmic costs and hardware utilization in Tables~\ref{tab:method_comparison}--\ref{tab:cost_breakdown}. Our CPU implementation also supports an optional 16-bit integer group pre-check ahead of the 32-bit $f_0$ checks. In the main text, the $83\times$ and $318\times$ operation-count reductions compare midpoint costs per analyzed second against the $116\,\mathrm{GFLOP/s_\mathrm{data}}$ midpoint of standard PyCBC. For the power-normalized comparison against GPU-accelerated \texttt{SGNL}, our conservative and fast presets sustain $804\times$ and $2{,}273\times$ real-time speed per $100\,\mathrm{W}$ (Table~\ref{tab:method_comparison}). Dividing by \texttt{SGNL}'s upper-bound figure of $10.6\times$ real-time per $100\,\mathrm{W}$ (measured on shorter waveforms in FP16 mode) gives a conservative $76\times$--$214\times$ throughput-per-watt advantage.

Finally, the dotted curves in Fig.~\optref{fig:speedup_frontier}{4}(b) evaluate coarser, reduced-bandwidth banks at $f_\mathrm{low} \in \{27, 32, 45, 60\}\,\mathrm{Hz}$ on the same O2 data. These banks use $f_s = 1024\,\mathrm{Hz}$, $f_\mathrm{high} = 500\,\mathrm{Hz}$, minimal match $0.95$, 1D effective spin, and stage overlap targets $\mathcal{M}_1 / \mathcal{M}_2 = 0.995 / 0.98$. Across the resulting sensitive-volume trade-off, screened three-stage filtering maintains an $\sim 100\times$ algorithmic efficiency advantage over standard PyCBC filtering on the same banks.

\subsection{Other Compact-Binary and Burst Pipelines (\texttt{IAS} and \texttt{cWB})}
\label{sec:supp_other}

We exclude pipelines without published $20\,\mathrm{Hz}$ BNS benchmarks from Fig.~\ref{fig:power_throughput} and Tables~\ref{tab:method_comparison}--\ref{tab:cost_breakdown}, but summarize two widely used searches for completeness. First, the \texttt{IAS} pipeline~\cite{Zackay:2019btq,Olsen:2022pin,Wadekar:2023kym,Wadekar:2023gea,Zhou:2026hcw} partitions BBH parameter space into geometric sub-banks with smooth amplitudes and linear SVD phase coordinates. It evaluates standard frequency-domain FFT correlations per template or harmonic mode~\cite{Wadekar:2023kym}, followed by single-detector triggering and $\mathcal{O}(1)$ coherent multi-detector ranking. Its per-template filtering cost and main-memory bottleneck therefore lie in the same regime as \texttt{FINDCHIRP}/PyCBC, while its harmonic decomposition for higher-multipole and precessing waveforms~\cite{Wadekar:2023kym,Zhou:2026hcw} can be combined directly with our three-stage factorization. Second, Coherent WaveBurst (\texttt{cWB}/\texttt{PycWB})~\cite{Necula:2012zz,Klimenko:2015ypf,Drago:2020kic,Xu:2023ioz} targets unmodeled bursts and short high-mass BBH mergers~\cite{KAGRA:2021vkt} via multi-resolution wavelet maps. A single unshifted pass is computationally light, whereas combining detectors across a sky grid before coherent event thresholding causes its sky-likelihood stage to repeat on every background time shift, scaling as $\mathcal{O}(N_\mathrm{slides})$~\cite{Drago:2020kic}.